\documentclass[%
 reprint,
superscriptaddress,
nofootinbib,
 amsmath,amssymb,
 aps,
]{revtex4-2}
\usepackage[utf8]{inputenc}
\usepackage{amsmath}
\usepackage[colorlinks=true]{hyperref} 
\hypersetup{colorlinks,
	citecolor=blue
}
\usepackage[dvipsnames]{xcolor}
\usepackage[caption=false]{subfig}
\usepackage{booktabs}

\usepackage{tikz}
\usetikzlibrary{patterns}
\usetikzlibrary{plotmarks}
\usetikzlibrary{matrix}
\usetikzlibrary{calc,shapes.misc,shapes.geometric}
\usepackage{slashed}
\usepackage{soul}

\usepackage{graphicx}
\usepackage{dcolumn}%
\usepackage{bm}
\newcommand{\beq} {\begin{equation}}
\newcommand{\eeq} {\end{equation}}
\newcommand{\beqn} {\begin{eqnarray}}
\newcommand{\eeqn} {\end{eqnarray}}
\newcommand{\overbar}[1]{\mkern 1.5mu\overline{\mkern-1.5mu#1\mkern-1.5mu}\mkern 1.5mu}

\begin{document}

\title{Nuclear-target dependence of transverse kinematic imbalances in semi-inclusive charged-current neutrino scattering}

\author{J. M. Franco-Patino}
\affiliation{
    INFN Sezione di Lecce, Via Arnesano, I-73100 Lecce, Italy
}
\affiliation{
	Instituto de Física Corpuscular (IFIC), Consejo Superior de Investigaciones Científicas (CSIC), E-46980 Paterna, Valencia, Spain
}

\author{M. B. Barbaro}
\affiliation{
    Dipartimento di Fisica, Universit\`a di Torino, Via P. Giuria 1, 10125 Torino, Italy
}
\affiliation{ 
    INFN, Sezione di Torino, Via Pietro Giuria 1, 10125 Torino, Italy
}

\date{\today}

\begin{abstract}
    We study the target dependence of lepton--proton kinematic imbalance in charged-current neutrino--nucleus scattering. We compare the MINER$\nu$A measurements on CH, C, H$_2$O, Fe, and Pb in a common neutrino beam with microscopic calculations of quasielastic proton knockout and non-quasielastic contributions from NuWro. In the quasielastic calculation, we use relativistic mean-field shell-model wave functions for the bound neutron and describe the outgoing proton with either a real, energy-dependent relativistic mean field or a complex relativistic optical potential. We also examine the effect of propagating the mean-field events through the NuWro intranuclear cascade and compare the results with calculations using a complex relativistic optical potential. For iron and lead, the cascade reduces the excess in the peak of the transverse momentum imbalance distribution. The net loss of selected events accounts for most of this reduction, with a smaller contribution from migration between bins. This reduction brings the peak closer to the data, although a deficit remains at large $\delta\alpha_T$ on lead. We also examine the double-differential muon-neutrino measurements on carbon and oxygen from T2K and the electron-neutrino measurement on argon from MicroBooNE, as well as muon neutrino measurements from SBND. For the MicroBooNE $\nu_e$ selection, which requires exactly one proton above threshold, the selection contribution remains negative in all angular bins after smearing.
\end{abstract}

\maketitle

\section{Introduction}
\label{sec:intro}  
An accurate description of neutrino–nucleus interactions is essential for precision measurements of neutrino oscillations. Nuclear effects influence the reconstruction of the incident neutrino energy, the identification of interaction channels, and the extrapolation of constraints between detectors with different target materials and acceptances. These effects are particularly relevant for charged-current (CC) quasielastic-like events, defined experimentally by the observed final-state particles. Such events receive contributions from quasielastic scattering, multi-nucleon processes, and pion production followed by absorption or other mechanisms that prevent the pion from satisfying the experimental thresholds. Consequently, their interpretation requires a consistent treatment of the primary interaction and the subsequent propagation of hadrons through the nuclear medium~\cite{ALVAREZRUSO20181}.

Measurements of the correlations between the outgoing charged lepton and proton provide information beyond that contained in inclusive lepton distributions. Transverse kinematic imbalance (TKI) observables exploit momentum conservation in the plane perpendicular to the incident neutrino direction, reducing the direct dependence on the unknown neutrino energy~\cite{PhysRevC.94.015503}. For quasielastic scattering on a stationary neutron without final-state interactions (FSI), the transverse momenta of the outgoing lepton and proton balance. Departures from this configuration probe the initial nucleon momentum, nuclear removal energy, multi-nucleon dynamics, and hadronic rescattering inside the residual nucleus. The magnitude of the imbalance, \(\delta p_T\), its projections on the transverse plane, and the angular variables \(\delta\alpha_T\) and \(\delta\phi_T\) offer complementary sensitivities to these mechanisms. Their interpretation nevertheless depends on the measured phase space, and no individual imbalance variable uniquely isolates a single nuclear effect~\cite{PhysRevC.94.015503,minerva_old}.

The potential of these observables has been established through measurements by T2K and MINER$\nu$A on hydrocarbon targets and by MicroBooNE and SBND on argon. Early T2K and MINER$\nu$A studies demonstrated the sensitivity of lepton–proton correlations to nuclear dynamics and identified limitations in the simultaneous description of the quasielastic peak and the distributions at larger imbalance~\cite{T2K_old,minerva_old}. Multi-differential measurements on argon subsequently extended these tests to a heavier nucleus and to restricted regions of the final-state kinematics~\cite{PhysRevD.108.053002}. The value of confronting several measurements simultaneously is also illustrated by combined generator-tuning studies, which use complementary TKI distributions to constrain initial-state and FSI models~\cite{PhysRevD.110.072016}.

Recent measurements considerably expand the scope of these comparisons. The MINER$\nu$A collaboration has measured quasielastic-like cross sections on C, CH, H$_2$O, Fe, and Pb in a common beam, providing a systematic investigation of the nuclear-target dependence of TKI distributions~\cite{minerva_A}. A new T2K measurement on carbon and oxygen resolves the correlations between \(\delta p_T\) and \(\delta\alpha_T\), and between the reconstructed initial-nucleon momentum and the muon scattering angle~\cite{t2k_newa,T2K_old}. The MicroBooNE collaboration has further extended kinematic-imbalance measurements to electron-neutrino interactions on argon, selecting events with one electron and exactly one proton above a specified kinetic-energy threshold~\cite{microboone}. The SBND collaboration has measured transverse kinematic imbalances in muon-neutrino interactions on argon, selecting events with one muon, exactly one proton above threshold, and no observed pion~\cite{SBND:2026TKI}. Together, these datasets probe different nuclei, neutrino spectra, lepton flavors, and proton requirements. Their complementarity allows the robustness of a nuclear model to be tested under substantially different conditions, provided that the flux and signal definition of each measurement are treated explicitly.

A central theoretical issue is the description of FSI in observables that retain information about the emitted proton. Within the relativistic distorted-wave impulse approximation (RDWIA), the outgoing proton is described by a scattering wave function in a nuclear potential, allowing the lepton and proton kinematics to be treated in an unfactorized calculation~\cite{GonzalezJimenez2022,FrancoPatino2022,Nikolakopoulos2022,FrancoPatino2023}. The energy-dependent relativistic mean-field (ED-RMF) approach~\cite{GonzalezJimenez2019,GonzalezJimenez2020} and calculations employing a complex phenomenological relativistic optical potential~\cite{PhysRevC.41.2737,Cooper1993,PhysRevC.80.034605} (ROP) provide different descriptions of the proton FSI. Previous applications to T2K, MINER$\nu$A, and MicroBooNE have established the sensitivity of semi-inclusive predictions to these choices~\cite{FrancoPatino2022,FrancoPatino2023}. Comparisons with intranuclear cascades require particular care: the imaginary part of the optical potential accounts for flux leaving the elastic channel, whereas a cascade follows secondary interactions and can retain re-scattered events that still satisfy the experimental signal definition. Benchmark studies have examined this relationship and identified differences between optical-potential and cascade predictions, as well as when both approaches are comparable~\cite{Nikolakopoulos2022,Nikolakopoulos2024}. Moreover, recent developments in multi-nucleon modeling emphasize the importance of the outgoing-nucleon distributions when interpreting measurements involving hadronic observables~\cite{Prasad2025}.

In this work, we compare the MINER$\nu$A, T2K, MicroBooNE and SBND measurements with RDWIA calculations, standalone NuWro~\cite{Golan2012,Niewczas2019} predictions, and a hybrid calculation in which RDWIA events obtained with a real potential are propagated through the NuWro intranuclear cascade to include inelastic FSI into the calculation. Those quasielastic predictions are supplemented by non-quasielastic contributions calculated also with NuWro. Comparisons with relativistic plane-wave impulse approximation (RPWIA) calculations allow us to examine the sensitivity to the treatment of the elastic FSI. We also examine how multi-nucleon emission induced by meson-exchange currents (MEC) affects the transverse imbalance distributions.

In our previous analyses of T2K, MINER$\nu$A, and MicroBooNE data~\cite{FrancoPatino2022,FrancoPatino2023}, we examined the sensitivity of semi-inclusive cross sections to the potential used to describe the ejected proton. Here we extend the comparison to the target dependence of the measured distributions. For each primary quasielastic event obtained with the ED-RMF model, we compare the final state before and after propagation through the NuWro intranuclear cascade. This allows us to determine how much of the change in a given bin comes from events entering or leaving the experimental selection and how much comes from events that remain in the sample with different final-state kinematics.

\section{Semi-inclusive Neutrino-nucleus quasielastic scattering within RDWIA}\label{sec:RDWIA}
In this section we briefly summarize the formalism to describe the neutrino-nucleus charged-current one proton knockout channel where an incoming neutrino with momentum $\mathbf{k_\nu}$ interacts with a nucleus $A$, and one lepton and one proton, with momenta $\mathbf{k_l}$ and $\mathbf{p_p}$, respectively, are produced. In the laboratory frame, where the $z$ axis is aligned with the incoming neutrino momentum, the flux-averaged six-differential semi-inclusive cross section is given by~\cite{FrancoPatino2022}: 
	\begin{widetext}
		\begin{align}\label{semi-inclusive}
		\left <\frac{d\sigma}{dk_{l}d\Omega_{l}dp_{p}d\Omega_{p}}\right >&=\frac{G_F^2\cos^2{\theta_c}k_l^2p_p^2}{64\pi^5}\int dE_m\, \phi(E_\nu)\frac{W_B}{E_Bf_{\text{rec}}}L_{\mu\nu}H^{\mu\nu} ,
		\end{align}
	\end{widetext}
where $\Omega_{l}$ and $\Omega_{p}$ are, respectively, the solid angles of the lepton and the ejected proton. The normalized neutrino energy distribution is denoted by $\phi(E_\nu)$. The residual system $B$ can be left in an excited state with invariant mass $W_B$ and total energy $E_B$, and the recoil factor is \(f_{\rm rec}=\left|1-(\mathbf q-\mathbf p_p)\cdot\hat{\mathbf z}/E_B\right|\)~\cite{FrancoPatino2022}. The integral runs over the kinematically allowed missing energies $E_m$ and the neutrino energy $E_\nu$ is determined by conservation of energy and momentum. $L_{\mu\nu}$ and $H^{\mu\nu}$ are the leptonic and hadronic tensors. Assuming that the impulse approximation is valid, the initial neutrino interacts with only one neutron of the target that is knocked out and turned into a proton. Then the proton travels through the residual nucleus undergoing FSI until it escapes. 

All information about the nuclear structure and FSI effects is contained inside the hadronic tensor. This is built from matrix elements of the nuclear current operator $\hat{J^\mu}$ between the initial nuclear state $\left|A\right>$ and the final hadronic state $\left|B,p_p\right>$, composed of the ejected proton and the undetected final nucleus,
    \begin{align}\label{hadronic_tensor_unfactorized}
        H^{\mu\nu} = \overline{\sum_{if}} J^\mu {J^{\nu}}^{\dagger} =\overline{\sum_{if}} \left<B,p_p\left|\hat{J}^\mu\right|A\right>\left<B,p_p\left|\hat{J}^\nu\right|A\right>^*,
    \end{align}
where $\overline{\sum}_{if}$ corresponds to the appropriate average over initial states and sum over final states. Since we will describe the initial state as a product of relativistic mean-field (RMF) single-particle states~\cite{Walecka1974,Horowitz1981} labeled with a quantum number $\kappa$, we introduce the hadron tensor for each shell $\kappa$, given by
\begin{align}\label{eq:hadronic_tensor}
    H_\kappa^{\mu\nu} = \rho_\kappa\left(E_m\right)\sum_{m_j, s_p}J_{\kappa, m_j, s_p}^{\mu}J_{\kappa, m_j, s_p}^{\nu*}
\end{align}
with $\rho_\kappa\left(E_m\right)$ the missing energy profile and
\begin{widetext}
    \begin{align}\label{eq:current}
        J_{\kappa, m_j, s_p}^\mu = \int d\mathbf{r}\, e^{i\mathbf{r}\cdot\mathbf{q}}\overbar{\Psi}^{s_p}\left(\mathbf{p_p},\mathbf{r}\right)\left(F_1\gamma^\mu +\frac{iF_2}{2m_p}\sigma^{\mu\nu}Q_\nu \right.
         \left. + G_A\gamma^\mu\gamma^5 + \frac{G_P}{2m_p}Q^\mu\gamma^5\right) \Phi_\kappa^{m_j}\left(\mathbf{r}\right)\, ,
    \end{align}
\end{widetext}
where $m_j$ is the third component of the total angular momentum $j$ of the bound nucleon, $s_p$ the spin projection of the ejected proton and $Q^{\mu}$ the four-momentum transfer. The wave functions $\Psi^{s_p}$ and $\Phi_\kappa^{m_j}$ are four-component Dirac spinors that describe, respectively, the scattered and bound nucleon and we have used the common CC2 expression for the one-body current operator~\cite{PhysRevC.102.064626}.

\subsection{Initial nuclear state}
\label{sec:initial_state}

In the relativistic distorted-wave approach used in this work, the initial nucleus is described within the independent-particle shell model (IPSM). The single-particle bound-state spinors $\Phi_\kappa^{m_j}(\mathbf{r})$ are obtained by solving the Dirac equation in the presence of self-consistent scalar and vector mean fields~\cite{Walecka1974,Horowitz1981},
\begin{align}
    \big[
    -i\boldsymbol{\alpha}\cdot\boldsymbol{\nabla}
    +\beta\big(m_n+S_n(r)\big)+V_n(r)
    \big]\Phi_\kappa^{m_j}
    =
    \varepsilon_\kappa\Phi_\kappa^{m_j},
    \label{eq:bound_dirac}
\end{align}
where $m_n$ is the neutron mass, $\varepsilon_\kappa$ is the single-particle energy, and $S_n(r)$ and $V_n(r)$ are the scalar and vector potentials acting on the bound neutron. The mean fields are determined from the nuclear densities using an effective interaction constrained by nuclear ground-state properties. We employ the NLSH parameterization~\cite{SHARMA1993377} for all the nuclei studied in this work.

In the pure IPSM adopted here, neutron removal from a given shell leaves the residual system in a discrete one-hole state. Consequently, each shell contributes at a fixed missing energy $E_{m,\kappa}$, and its missing-energy profile $\rho_\kappa(E_m)$ is a Dirac delta distribution. Using the normalization convention of Eq.~\eqref{eq:hadronic_tensor}, we write
\begin{align}
\rho_\kappa(E_m)
=
\frac{n_\kappa}{2j_\kappa+1}
\delta\big(E_m-E_{m,\kappa}\big),
\label{eq:rho_shell_ipsm}
\end{align}
where $n_\kappa$ is the number of neutrons occupying the shell and $2j_\kappa+1$ its degeneracy. For a completely filled shell, one has that $n_\kappa=2j_\kappa+1$ and $\rho_\kappa(E_m)=\delta(E_m-E_{m,\kappa})$. The total neutron missing energy distribution is therefore
\begin{align}
\rho(E_m)
&=
\sum_\kappa (2j_\kappa+1)\rho_\kappa(E_m)
\nonumber\\
&=
\sum_\kappa n_\kappa
\delta\big(E_m-E_{m,\kappa}\big),
\label{eq:rho_total_ipsm}
\end{align}
with the normalization
\begin{align}
\int dE_m\,\rho(E_m)
=
\sum_\kappa n_\kappa
=
N,
\label{eq:rho_normalization}
\end{align}
where $N$ is the neutron number of the target.

The hadronic tensor is obtained by adding the contributions from the different residual one-hole states incoherently,
\begin{align}
H^{\mu\nu}=\sum_\kappa H_\kappa^{\mu\nu}.
\label{eq:hadronic_tensor_shell_sum}
\end{align}
The same initial-state description is used for all the RDWIA models considered in the following, so their differences arise from the treatment of the ejected proton.

\subsection{Final-state interactions}
\label{sec:fsi_models}

Within RDWIA, the distortion of the outgoing proton with the residual nuclear system is incorporated through the scattering spinor $\Psi^{s_p}(\mathbf{p_p},\mathbf{r})$ entering Eq.~\eqref{eq:current}. This spinor is calculated from the Dirac equation with scalar and vector potentials and the appropriate scattering boundary conditions. The corresponding Hamiltonian has the form
\begin{align}
h_p(E_p)
=
-i\boldsymbol{\alpha}\cdot\boldsymbol{\nabla}
+\beta\big[m_p+S_p(r;E_p)\big]
+V_p(r;E_p)+V_C(r),
\label{eq:continuum_dirac_operator}
\end{align}
where $E_p=\sqrt{p_p^2+m_p^2}$, $S_p$ and $V_p$ denote the nuclear scalar and vector potentials for the outgoing proton, and $V_C$ is the Coulomb potential in the field of the residual system. Different choices of these potentials lead to the following descriptions of the final state.

\medskip
\noindent\textit{Energy-dependent relativistic mean field
(ED-RMF).}
\medskip

In the ED-RMF approach, the nuclear potentials are constructed from the mean fields obtained by the RMF calculation modified by an energy-dependent function,
\begin{align}
S^{\mathrm{ED\text{-}RMF}}(r;T_p)
&=f_b(T_p)S^{\mathrm{RMF}}(r),
\nonumber\\
V^{\mathrm{ED\text{-}RMF}}(r;T_p)
&=f_b(T_p)V^{\mathrm{RMF}}(r),
\label{eq:edrmf_potentials}
\end{align}
where $T_p=E_p-m_p$ and the Coulomb contribution is treated separately. The phenomenological function $f_b$ reduces the strength of the nuclear potentials as the proton kinetic energy increases, improving the agreement of the model with inclusive electron data on carbon~\cite{GonzalezJimenez2019,GonzalezJimenez2020}.

At low proton energies, the ED-RMF potentials remain close to the original RMF fields, reducing the spurious contributions associated with the overlap between bound and continuum states. At higher energies, where such overlaps become less important, the weaker potentials provide a considerable improvement of the original RMF model when compared with inclusive electron data. Since the potentials are real, the ED-RMF model includes distortion without an absorptive loss of flux. It does not, however, explicitly resolve the secondary hadronic channels generated by rescattering inside the residual nucleus. 

\medskip
\noindent\textit{Relativistic optical potential (ROP).}
\medskip

In the ROP approach, the outgoing proton is described using complex, energy-dependent scalar and vector optical potentials,
\begin{align}
S_p^{\mathrm{ROP}}(r;E_p)
&=S_R(r;E_p)+iS_I(r;E_p),
\nonumber\\
V_p^{\mathrm{ROP}}(r;E_p)
&=V_R(r;E_p)+iV_I(r;E_p).
\label{eq:rop_potentials}
\end{align}
These phenomenological potentials are constrained by elastic proton-nucleus scattering data on several targets~\cite{PhysRevC.41.2737,Cooper1993,PhysRevC.80.034605}. The real parts of these potentials modify the propagation of the outgoing proton, while their imaginary parts account for the transfer of flux from the elastic proton–residual-nucleus channel to other reaction channels.

This treatment is appropriate for exclusive nucleon knockout to a specified state of the residual nucleus, like the one typically obtained in $\left(e,e'p\right)$ experiments~\cite{Udias1993,Udias1995,Udias2001}. Its application to a semi-inclusive neutrino measurement requires consideration of the experimental signal definition: events involving secondary interactions can still contribute if the final-state particles satisfy the imposed cuts. Such contributions are not explicitly recovered by summing the ROP one-proton knockout results over the occupied shells. The ROP calculation therefore provides a description of the direct knockout contribution with absorption, whose relation to the measured sample depends on its kinematic and topological restrictions~\cite{FrancoPatino2022,FrancoPatino2023}.

\medskip
\noindent\textit{Relativistic plane-wave impulse approximation
(RPWIA).}
\medskip

As a reference, we also consider the limit in which all final-state potentials are set to zero. The ejected proton is then represented by a free Dirac plane wave,
\begin{align}
\Psi_{\mathrm{RPWIA}}^{s_p}
(\mathbf{p_p},\mathbf{r})
\propto
u(\mathbf{p_p},s_p)
e^{i\mathbf{p_p}\cdot\mathbf{r}},
\label{eq:rpwia_spinor}
\end{align}
where $u(\mathbf{p_p},s_p)$ is a positive-energy free-proton spinor. This approximation neglects both nuclear and Coulomb distortion while retaining the RMF description of the bound neutron. Comparison with the ED-RMF and ROP results allows the effects of final-state distortion and absorption to be assessed. For all three descriptions of the outgoing proton, the hadronic tensor is constructed directly from the nuclear current matrix elements in Eq.~\eqref{eq:current}, without assuming that the cross section factorizes into an elementary neutrino--nucleon cross section and a nuclear spectral function. Such a factorization is used, for example, in Ref.~\cite{PhysRevD.72.053005}.

\section{Combination of ED-RMF with the NuWro intranuclear cascade}
\label{sec:edrmf_nuwro}

The experimental signals considered in this work are defined by the particles emerging from the nucleus and the kinematic cuts they must satisfy. Consequently, they can receive contributions from events in which the proton produced in the primary interaction undergoes secondary collisions before leaving the nucleus. These secondary collisions can modify the proton momentum, transfer energy to the residual system, and lead to the emission of additional nucleons. A description of the measured final states therefore requires extending the microscopic one-nucleon knockout calculation to account for these processes.

To this end, we follow the approach of  Ref.~\cite{Nikolakopoulos2024} and combine the microscopic ED-RMF calculation with the intranuclear cascade (INC) implemented in NuWro~\cite{Golan2012,Niewczas2019}. The ED-RMF calculation describes the primary quasielastic interaction, including the distortion of the outgoing proton wave function by the real scalar and vector potentials. The resulting events are subsequently propagated through the cascade, which describes secondary interactions within the residual nucleus. We describe the initial nucleus using the independent-particle shell model introduced in Sec.~\ref{sec:initial_state}, assigning a discrete missing energy to each neutron shell. Within this combination, two aspects of FSI are distinguished. The ED-RMF potential describes the distortion associated with proton propagation in the mean field, without explicitly opening additional reaction channels. The cascade describes secondary interactions that can redistribute the quasielastic strength among different hadronic final states. 

We initialize the cascade with ED-RMF events to avoid counting the same flux loss twice. The imaginary part of the ROP already removes flux from the direct-knockout channel, while the cascade accounts for part of that loss through explicit secondary collisions. We therefore calculate the ROP cross section separately. It provides a benchmark for the subset of cascade events in which the proton leaves the nucleus without a secondary collision, although the two approaches can predict different attenuation depending on the proton kinematics~\cite{Nikolakopoulos2022}.

\section{Comparison with experimental measurements}

\begin{figure}[!ht]
    \centering
    \includegraphics[width=0.5\textwidth]{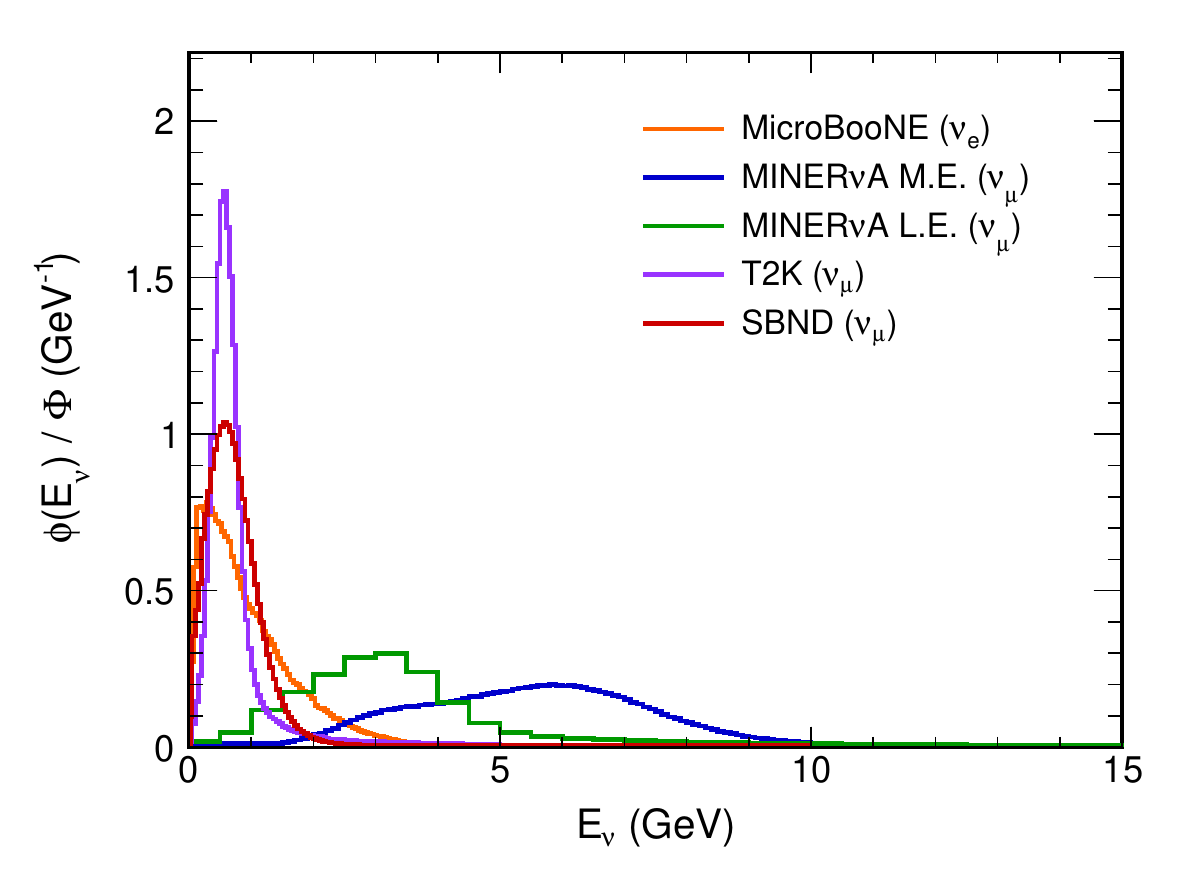}
    \caption{Neutrino energy spectra used in this work, normalized to unit area. The MINER$\nu$A low-energy (L.E.) and medium-energy (M.E.) spectra are shown separately.}
    \label{fig:fluxes}
\end{figure}

In this section, we show the predictions of the RDWIA models and NuWro 25.11 compared with the flux-folded cross-section data collected by MINER$\nu$A, T2K, MicroBooNE and SBND. The MINER$\nu$A A-dependence measurement compares the same observables on CH, C, H2O, Fe, and Pb in a common neutrino beam~\cite{minerva_A}. The T2K measurements considered here use hydrocarbon, carbon, and oxygen targets~\cite{t2k_newa,T2K_old}, while MicroBooNE and SBND both measure scattering on argon~\cite{microboone,SBND:2026TKI}. The fluxes used for each experiment are shown in Fig.~\ref{fig:fluxes}. Throughout this section, the ED-RMF, ROP, and RPWIA predictions refer to the microscopic QE calculations described in Sec.~\ref{sec:RDWIA} plus the non-QE contributions (MEC, pion production and absorption, and deep inelastic scattering) calculated with NuWro. The label ED-RMF+INC denotes the corresponding hybrid calculation where ED-RMF events are propagated through the NuWro INC. The Supplemental Material~\cite{SupMat} reports the $\chi^2$ values for the individual distributions, evaluated with the experimental covariance matrices.

For all the experiments, the cross sections are given in terms of variables that measure the transverse kinematic imbalance. They are defined in terms of the transverse momenta of the outgoing lepton and proton
	\begin{align}
        \delta p_{T} =& \left| {\bf \delta p_T}\right| =  \left| {\bf k_{l, T}}+{\bf p_{p,T}}\right|\,,	\\\nonumber
		\delta\alpha_{T} =& \arccos \left(- \frac {{\bf k_{l, T}}\cdot{\bf \delta p_T}} {\left|{\bf k_{l, T}}\right| \, \left|{\bf \delta p_T}\right| }\right)\,,
		\\\nonumber
		\delta\phi_{T} =&\arccos \left(- \frac{{\bf k_{l, T}}\cdot{\bf  p_{p,T}}}{\left| {\bf k_{l, T}} \right| \, \left| \bf  p_{p,T}\right| }\right)
			\,.
	\end{align}
In Table~\ref{tab:kinematic-cuts} we summarize the kinematic restrictions applied to the different experimental measurements. These cuts complement the specific signal definition used by each experiment, which is described in detail in the following subsections.
\begin{table*}[htbp]
  \centering
  \small
  \begin{tabular}{@{}lcc@{}}
    \toprule
    Experimental data & Lepton cuts & Proton cuts \\
    \midrule
    \shortstack[l]{MINER$\nu$A A-dependence~\cite{minerva_A}}
      & \shortstack{$2 < p_\mu < 20\,\mathrm{GeV}$\\$\theta_\mu < 17^\circ$}
      & \shortstack{$0.5 < p_p < 1.1\,\mathrm{GeV}$\\$\theta_p < 70^\circ$} \\
    \addlinespace
    \addlinespace
    \shortstack[l]{Early MINER$\nu$A~\cite{minerva_old}}
      & \shortstack{$1.5 < p_\mu < 10\,\mathrm{GeV}$\\$\theta_\mu < 20^\circ$}
      & \shortstack{$0.45 < p_p < 1.2\,\mathrm{GeV}$\\$\theta_p < 70^\circ$} \\
    \addlinespace
    \addlinespace
    \shortstack[l]{Early T2K~\cite{T2K_old}}
      & \shortstack{$p_\mu > 0.25\,\mathrm{GeV}$\\$\cos\theta_\mu > -0.6$}
      & \shortstack{$0.45 < p_p < 1.0\,\mathrm{GeV}$\\$\cos\theta_p > 0.4$} \\
    \addlinespace
    \addlinespace
    \shortstack[l]{T2K C/O measurement~\cite{t2k_newa}}
      & \shortstack{$0.225 < p_\mu < 10\,\mathrm{GeV}$\\$\cos\theta_\mu > -0.6$}
      & \shortstack{$0.525 < p_p < 1.0\,\mathrm{GeV}$\\$\cos\theta_p > 0.3$} \\
    \addlinespace
    \addlinespace
    \shortstack[l]{MicroBooNE~\cite{microboone}}
      & $T_e > 30\,\mathrm{MeV}$
      & \shortstack{$T_p > 50\,\mathrm{MeV}$\\$\cos\theta_{ep} > -0.9$} \\
    \addlinespace
    \addlinespace
    \shortstack[l]{SBND~\cite{SBND:2026TKI}}
      & $0.22 \le p_\mu < 1.0\,\mathrm{GeV}$
      & $0.30 \le p_p < 1.0\,\mathrm{GeV}$ \\
    \bottomrule
  \end{tabular}
  \caption{Kinematic cuts implemented in the model--data comparisons. The angles $\theta_\mu$ and $\theta_p$ are measured relative to the beam direction, and $\theta_{ep}$ is the electron--proton opening angle. The quantities $T_e$ and $T_p$ denote kinetic energies of the electron and the proton, respectively. MINER$\nu$A uses the highest-momentum proton among those satisfying its proton acceptance, whereas T2K applies the restrictions to the leading proton. MicroBooNE and SBND require exactly one proton above the stated momentum or kinetic energy threshold; both selections allow additional subthreshold protons.}
  \label{tab:kinematic-cuts}
\end{table*}

\subsection{MINERvA}\label{sec:minerva}

The MINER$\nu$A A-dependence measurement~\cite{minerva_A} allows us to study the TKI distributions from light to heavy targets in a common beam. The measurement selects a muon and at least one proton satisfying the kinematic acceptance, using the highest-momentum accepted proton to construct the observables. The signal excludes mesons, baryons heavier than neutrons, and photons above 10 MeV, while allowing lower-energy photons, including those from nuclear de-excitation. The measured distributions include $\delta p_T$, $\delta\alpha_T$, $\delta\phi_T$, and the transverse projections $\delta p_{Tx}$ and $\delta p_{Ty}$ for CH, carbon, water, iron, and lead.

The earlier MINER$\nu$A measurement~\cite{minerva_old} provides an additional hydrocarbon comparison using a lower energy beam and different cuts, as shown in Table~\ref{tab:kinematic-cuts}. For the NuWro simulations, we use the local Fermi gas (LFG) model for the description of the initial state for CH and Pb and the available spectral function (SF) models for C, O and Fe.

Single-pion production is described using the Ghent hybrid model implemented in NuWro~\cite{GonzalezJimenez2017Electroweak,Yan2024Ghent}, while charged-current deep-inelastic scattering (DIS) is modeled using leading-order GRV94 parton distribution functions~\cite{Gluck1995GRV94} with Bodek--Yang corrections~\cite{BodekYang2002DIS}, and hadronization handled by PYTHIA~6~\cite{Sjostrand2006Pythia}.

For the MINER$\nu$A A-dependence measurement we use the SuSAv2-MEC model implemented in NuWro~\cite{Megias2016SuSAv2,RuizSimo2017MEC}. The model accounts for charged-current two-particle--two-hole (2p2h) excitations induced by vector and axial two-body currents, with the nuclear responses evaluated within a relativistic Fermi gas model where each nucleus is characterized by the mass number A and Fermi momentum $k_F$. However, for $^{56}$Fe and $^{208}$Pb, NuWro uses the tabulated $^{16}$O MEC response per nucleon. To account approximately for the target dependence, we rescale the total MEC contribution for these two nuclei by $[k_F(A)/k_F(^{16}\mathrm{O})]^2$, motivated by the approximate $k_F^2$ dependence of the per-nucleon MEC response at its peak~\cite{PhysRevC.95.065502}. Using Fermi momenta of 230, 241, and $248~\mathrm{MeV}$ for oxygen, iron, and lead, respectively, we obtain rescaling factors of 1.098 for iron and 1.163 for lead with respect to the default NuWro prediction for these nuclei.

\begin{figure*}[!ht]
    \centering
    \includegraphics[width=\textwidth]{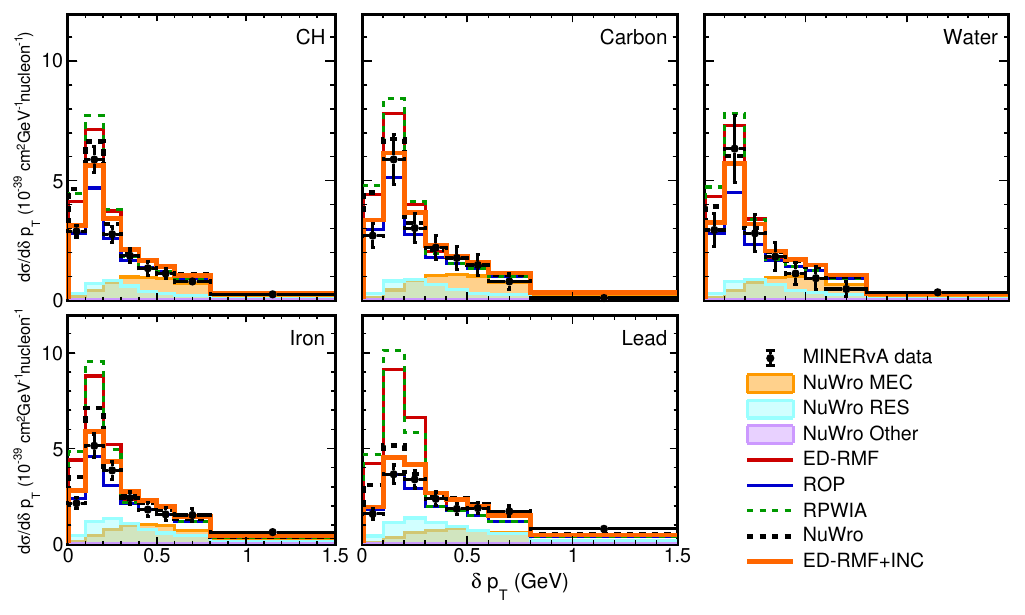}
    \caption{Differential cross sections as a function of $\delta p_T$ for CH, carbon, water, iron, and lead normalized by the number of target nucleons. We compare the MINER$\nu$A data~\cite{minerva_A} with the ED-RMF, ROP, RPWIA, NuWro, and ED-RMF+INC predictions. The NuWro non-QE contributions are also shown separately, where RES is single-pion production and other corresponds to DIS. The MEC contribution is calculated using SuSAv2, with the rescaling described in the text applied to iron and lead.}
    \label{fig:minerva-delta-pt}
\end{figure*}

Figure~\ref{fig:minerva-delta-pt} shows the $\delta p_T$ distributions for CH, carbon, water, iron, and lead. The ED-RMF and RPWIA predictions exhibit an excess in the low-imbalance peak, which is larger for the heavy targets. Applying the INC to the ED-RMF predictions substantially reduces this strength and brings the iron and lead peaks closer to the data. The ROP predictions, which use energy-dependent A-independent potentials for C, O and Pb, and energy-dependent A-dependent potential for Fe, also give a lower peak than ED-RMF, as well as the NuWro calculation for heavier nuclei.

\begin{figure*}[!ht]
    \centering
    \includegraphics[width=\textwidth]{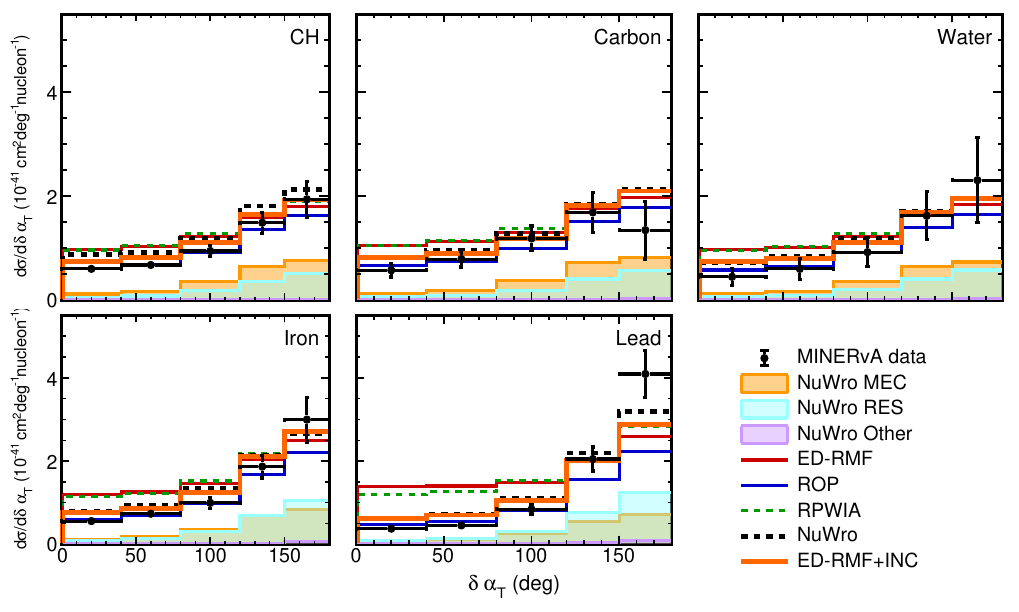}
    \caption{As in Fig.~\ref{fig:minerva-delta-pt} but for $\delta\alpha_T$.}
    \label{fig:minerva-delta-at}
\end{figure*}

\begin{figure*}[!ht]
    \centering
    \includegraphics[width=\textwidth]{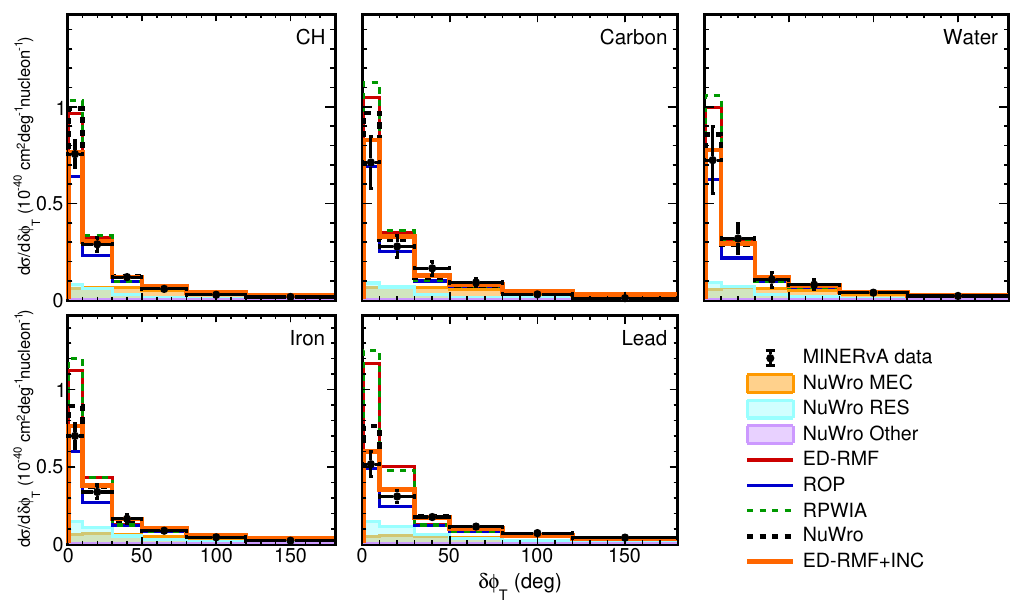}
    \caption{As in Fig.~\ref{fig:minerva-delta-pt} but for $\delta\phi_T$.}
    \label{fig:minerva-delta-phit}
\end{figure*}

For $\delta\alpha_T$, shown in Fig.~\ref{fig:minerva-delta-at}, lead presents a particularly demanding test: the cascade reduces the ED-RMF excess at small angles, but the prediction still lies above the data there, and all models underestimate the last bin. A change in the overall normalization would improve one end of the distribution at the expense of the other. In $\delta\phi_T$ , Fig.~\ref{fig:minerva-delta-phit}, the cascade suppresses the strength near the back-to-back transverse configuration for all five targets and improves the heavy-target comparison.

Our main calculations use the independent-particle shell model. More detailed spectral-function descriptions, such as that of González-Jiménez et al.~\cite{GonzalezJimenez2022}, include the fragmentation of shell strength and a correlated contribution at large missing energy and momentum. These ingredients can improve the description of observables sensitive to the initial nuclear state. For the MINER$\nu$A carbon distributions considered here, the differences between the IPSM and spectral-function predictions are small, both before and after the cascade (Fig. S1 of the Supplemental Material~\cite{SupMat}). In particular, the reduction of the low-\(\delta p_T\) peak persists with either initial-state description.

\begin{figure*}[!ht]
    \centering
    \includegraphics[width=\textwidth]{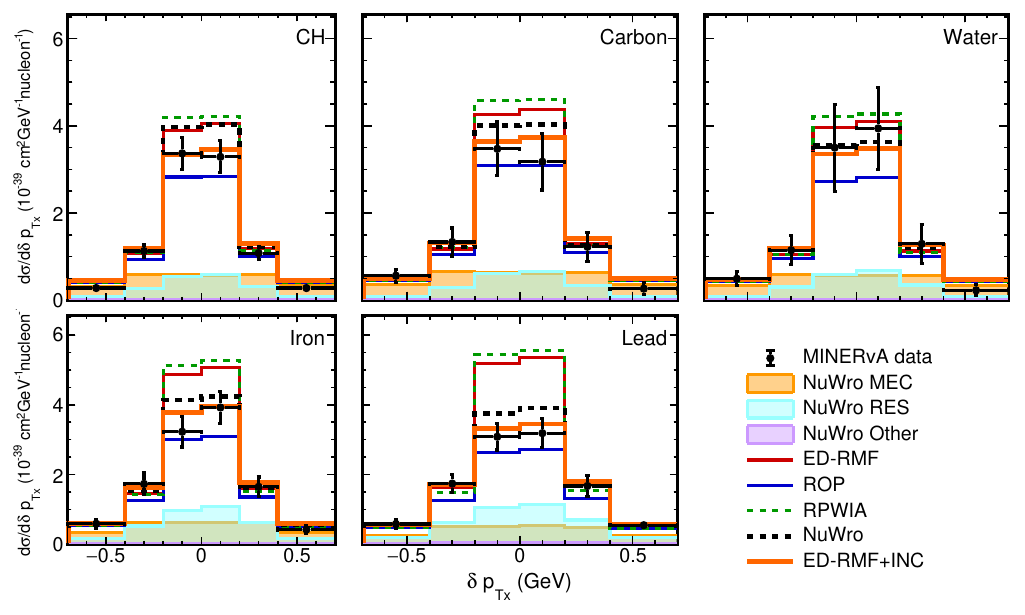}
    \caption{As in Fig.~\ref{fig:minerva-delta-pt} but for $\delta p_{Tx}$. The x-axis is taken to be perpendicular to the leptonic plane.}
    \label{fig:minerva-delta-ptx}
\end{figure*}

\begin{figure*}[!ht]
    \centering
    \includegraphics[width=\textwidth]{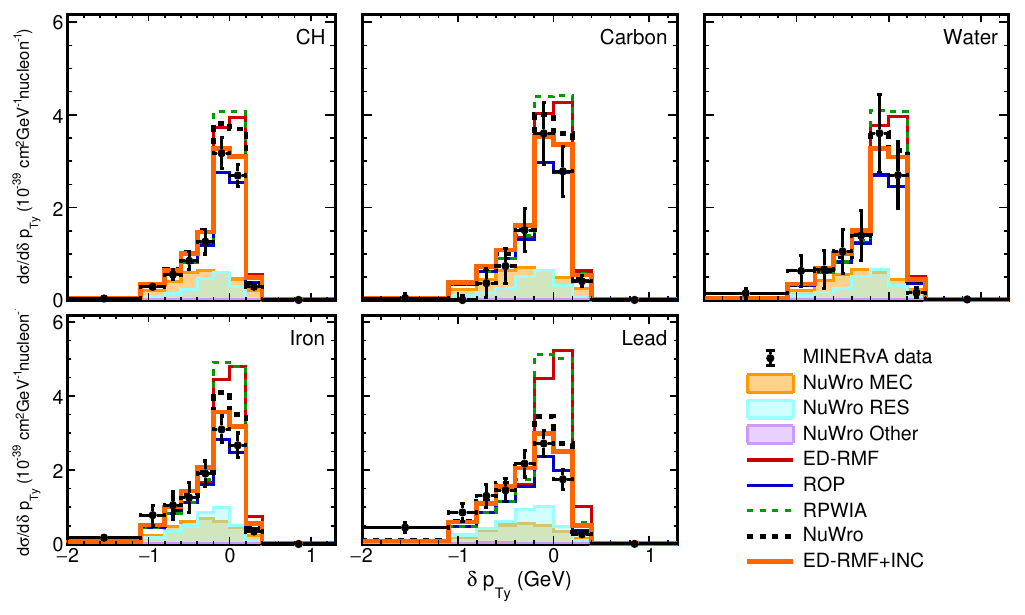}
    \caption{As in Fig.~\ref{fig:minerva-delta-pt} but for $\delta p_{Ty}$,
    the projection of $\delta\mathbf{p}_T$ along the direction opposite to
    the muon transverse momentum.}
    \label{fig:minerva-delta-pty}
\end{figure*}

The $\delta p_T$ components provide complementary information. The cascade reduces the strength near $\delta p_{Tx}=0$ with the largest reduction on lead (Fig.~\ref{fig:minerva-delta-ptx}). For lead the hybrid ED-RMF+INC prediction comes closer to the measured central values near zero, while ROP predicts a lower cross section there, illustrating that the relative performance of these two descriptions depends on the observable. The cascade also reduces the strength near \(\delta p_{Ty}=0\), but discrepancies persist at negative \(\delta p_{Ty}\), particularly on iron and lead (Fig.~\ref{fig:minerva-delta-pty}).


\begin{figure}[!ht]
    \centering
    \includegraphics[width=0.5\textwidth]{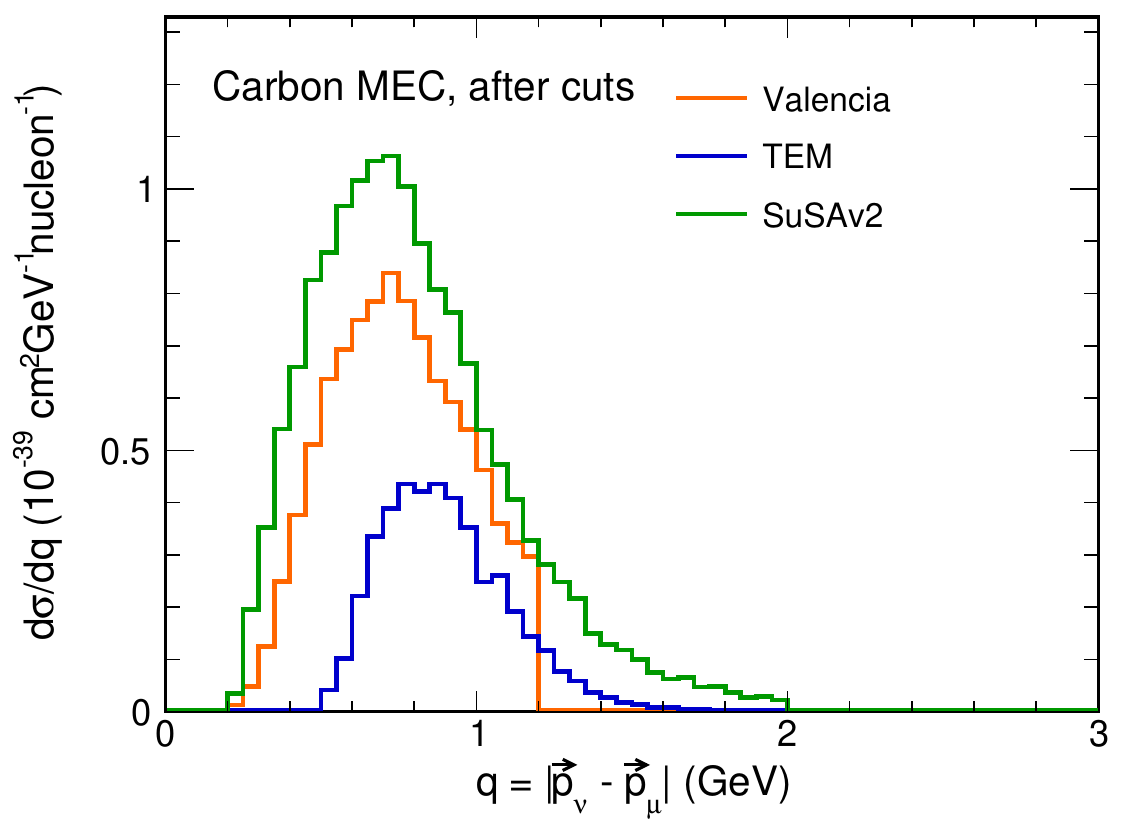}
    \caption{
        Flux-averaged MEC contribution to \(d\sigma/dq\) per target nucleon on carbon, calculated with the Valencia~\cite{Sobczyk2020Valencia,Prasad2025}, TEM~\cite{Bodek2011TEM,Sobczyk2012Multinucleon} and SuSAv2~\cite{Megias2016SuSAv2,RuizSimo2017MEC} models as implemented in NuWro. The calculations use the MINER\(\nu\)A medium-energy flux and the cuts in Table~\ref{tab:kinematic-cuts}.}
    \label{fig:SuSAvsvalencia}
\end{figure}

The previous comparisons have established the importance of the MEC contribution in a large fraction of the phase-space, especially at large $\delta p_T$ and $\delta\alpha_T$ imbalances. However, the dominant component of neutrinos with high energies ($<E_\nu> \approx 6$ GeV) present in the MINER$\nu$A M.E. flux reveals a deficiency of some MEC models implemented in generators that deserves some attention. In Fig.~\ref{fig:SuSAvsvalencia} we show the flux-folded MEC contribution to \(d\sigma/dq\) on carbon after the MINER$\nu$A cuts, calculated with the Valencia~\cite{Sobczyk2020Valencia,Prasad2025}, TEM~\cite{Bodek2011TEM,Sobczyk2012Multinucleon}, and SuSAv2~\cite{Megias2016SuSAv2,RuizSimo2017MEC} models as implemented in NuWro. Figure~\ref{fig:SuSAvsvalencia} shows a sharp drop of the Valencia prediction at $q=1.2$ GeV, reflecting the momentum-transfer restriction imposed in the implementation of the model in the generators. Both the Valencia and SuSAv2-MEC implementations in generators employ precalculated nuclear response tables, with the SuSAv2-MEC tables extending up to $q=2$ GeV. The Valencia prediction is limited to $q=1.2$ GeV because the underlying theoretical model is designed for relatively low momentum transfers; this cutoff therefore reflects the model’s range of applicability rather than a physical threshold beyond which multi-nucleon processes vanish. The transverse enhancement model (TEM) is included as a phenomenological reference: it describes the transverse enhancement observed in electron scattering through modifications of the nucleon magnetic form factor, rather than through an explicit microscopic calculation of two-body currents.

\begin{figure*}[!ht]
    \centering
    \includegraphics[width=\textwidth]{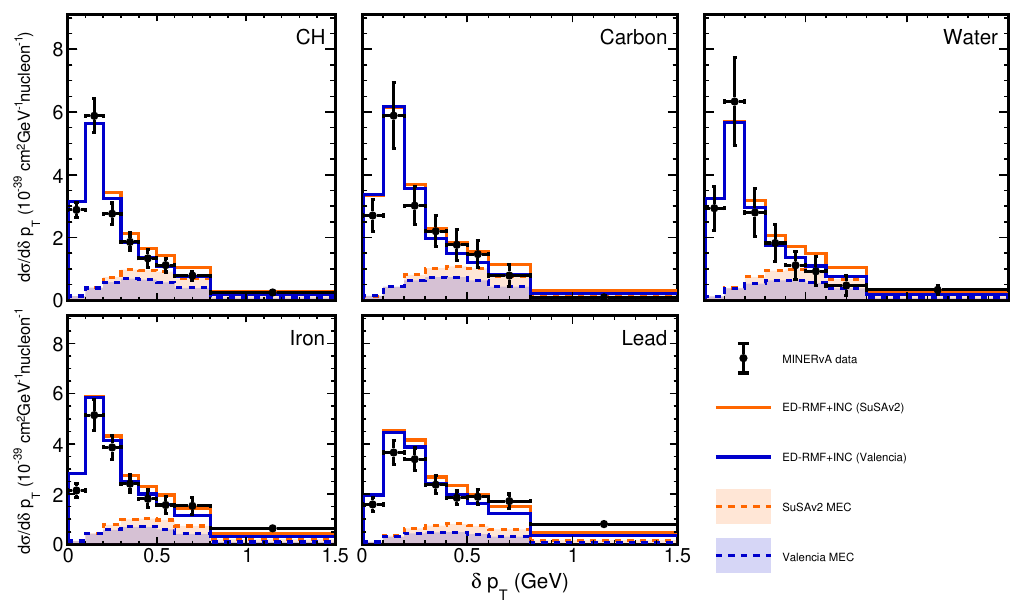}
    \caption{\label{fig:minerva-delta-pt2}
  Differential cross sections per target nucleon as a function of $\delta p_T$ for CH, carbon, water, iron, and lead. The MINER$\nu$A data~\cite{minerva_A} are compared with ED-RMF+INC predictions obtained using the SuSAv2 and Valencia MEC models. The two MEC contributions are also shown separately. For iron and lead, the $k_F$-dependent rescaling described in the text is applied to the SuSAv2 MEC contribution.  }
\end{figure*}

\begin{figure*}[!ht]
    \centering
    \includegraphics[width=\textwidth]{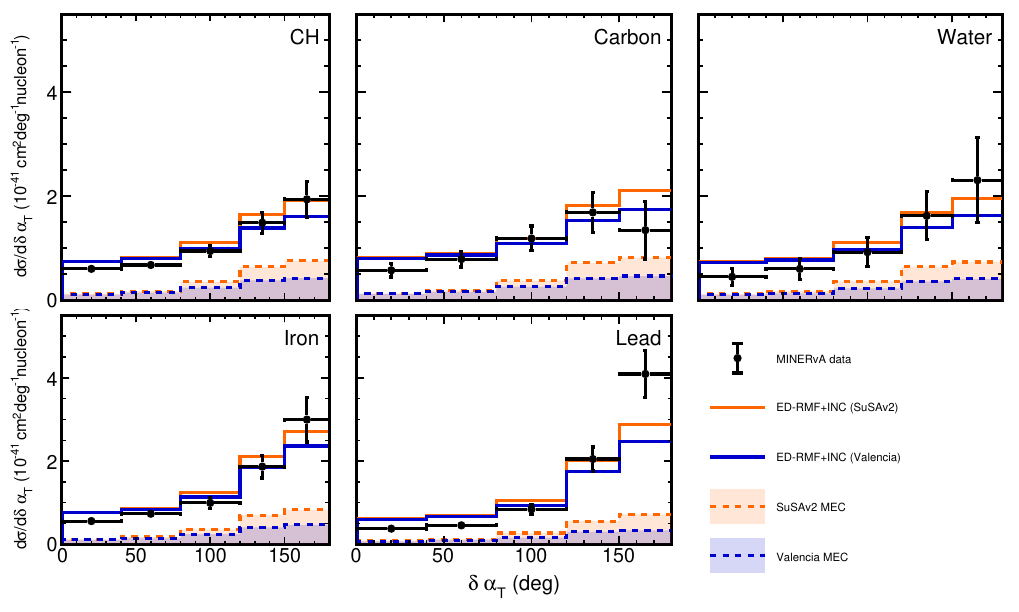}
    \caption{As in Fig.~\ref{fig:minerva-delta-pt2} but for $\delta\alpha_T$.}
    \label{fig:minerva-delta-alphat2}
\end{figure*}

In Figs.~\ref{fig:minerva-delta-pt2}--\ref{fig:minerva-delta-alphat2} we show the cross sections as functions of $\delta p_T$ and $\delta\alpha_T$ calculated with the quasielastic channel predicted by the ED-RMF+INC model and Valencia and SuSAv2 models for the MEC channel. The two predictions are very close in the low-$\delta p_T$ and low-$\delta\alpha_T$ regions, where the quasielastic channel dominates. The differences become more visible in the tail of the $\delta p_T$ distribution and for large $\delta\alpha_T$ imbalances. Both calculations overestimate the data at small $\delta\alpha_T$ for all five targets, so changing the MEC model alone does not resolve the discrepancy in the angular distribution. Since the QE, RES, and DIS contributions and the cascade treatment are held fixed in Figs.~\ref{fig:minerva-delta-pt2}--\ref{fig:minerva-delta-alphat2}, the remaining discrepancies cannot be attributed to a particular reaction mechanism or to its treatment of final-state interactions.

\begin{figure*}[!htbp]
      \centering
      \includegraphics[width=0.48\textwidth]{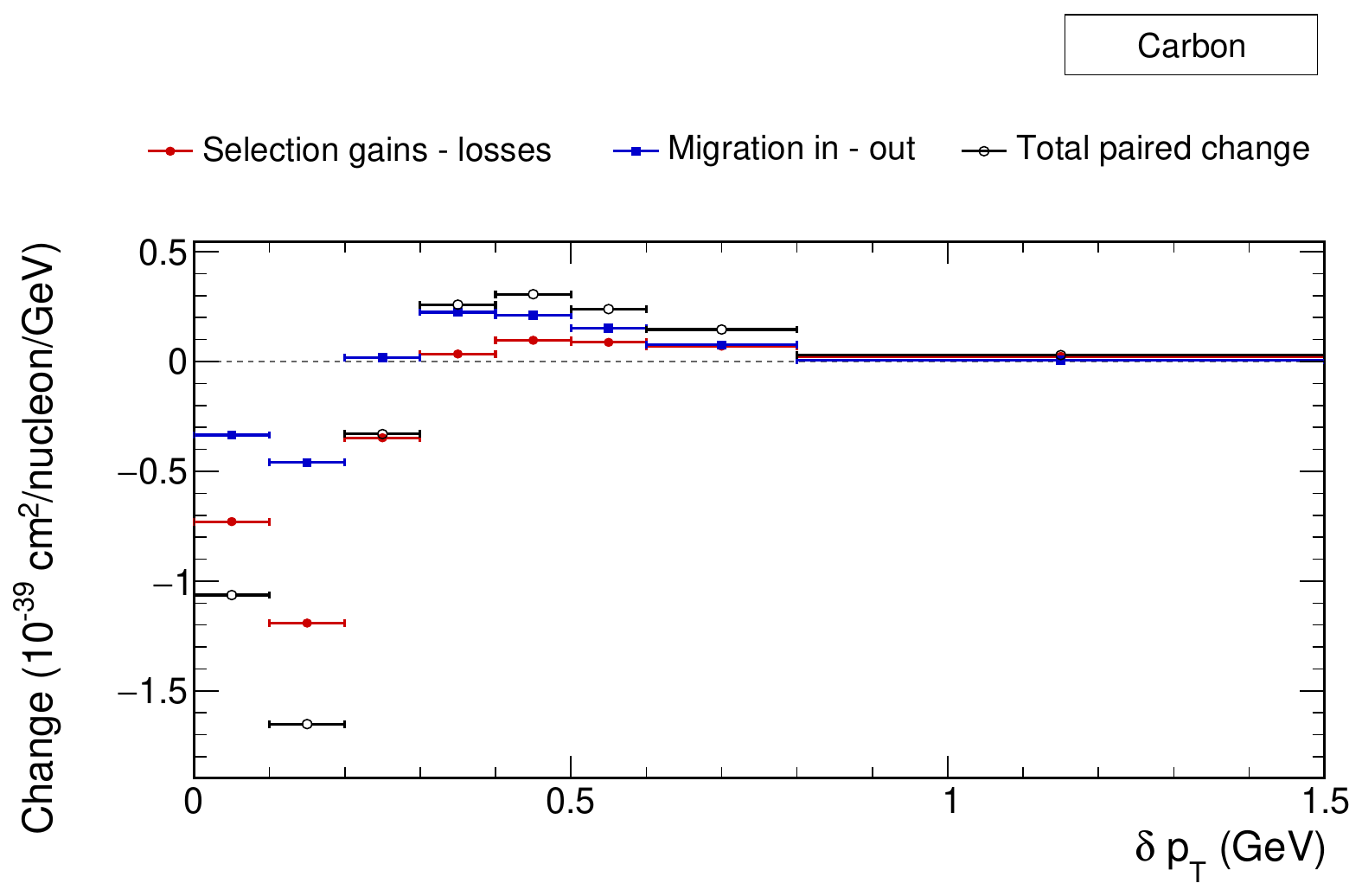}
      \hfill
      \includegraphics[width=0.48\textwidth]{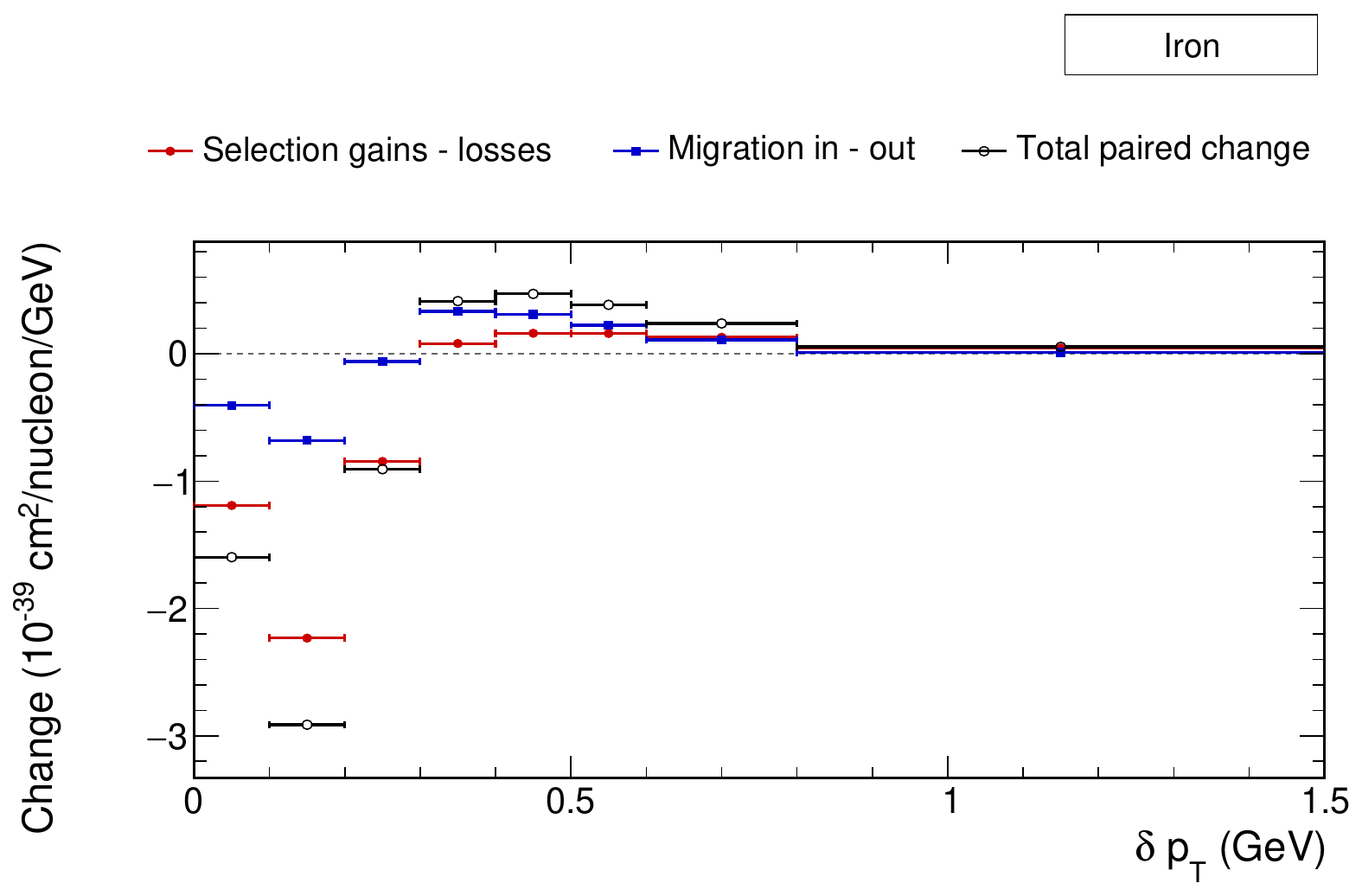}
  
      \par\medskip
      \includegraphics[width=0.48\textwidth]{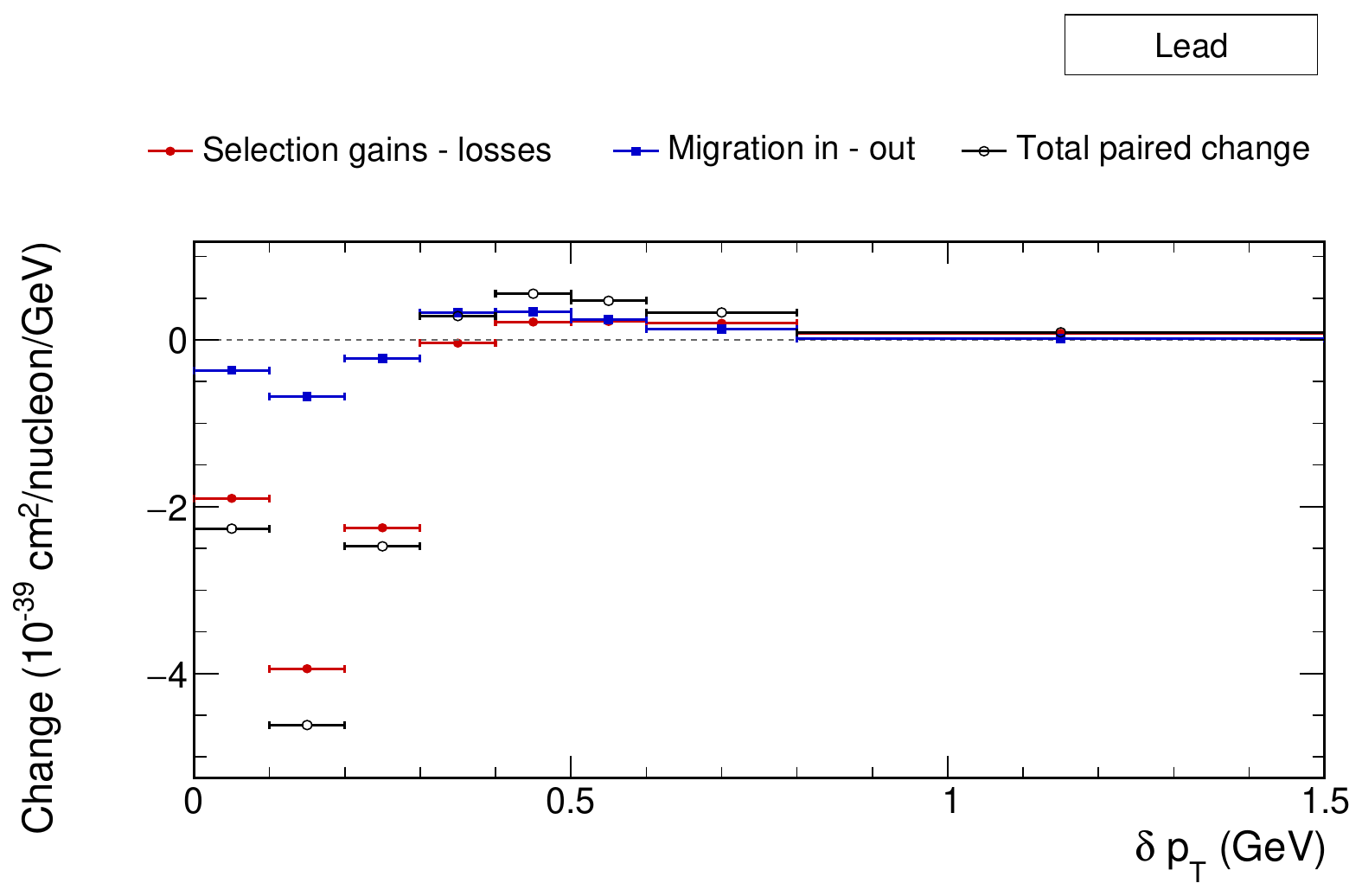}
  
      \caption{Cascade-induced change in the predicted differential cross section per target nucleon as a function of $\delta p_T$ for carbon (top left), iron (top right), and lead (bottom). Blue squares show net migration into each bin for events passing the selection both before and after applying the cascade to the ED-RMF prediction. Red circles show selection gains minus losses, assigned to the final bin for gains and the initial bin for losses. Black open circles show the sum of both contributions. Positive (negative) values indicate an increase (decrease) relative to the pre-cascade ED-RMF prediction. Horizontal bars indicate experimental bin widths.}
      
      \label{fig:balance}
\end{figure*}

To clarify how the cascade modifies the selected cross section and its nuclear dependence, we compare the same events before and after propagation through the nucleus. Figure~\ref{fig:balance} shows the resulting change in the $\delta p_T$ distributions for carbon, iron, and lead, separated into two contributions. The migration term, defined as inflow minus outflow, accounts for events that satisfy the experimental selection both before and after the cascade but move between $\delta p_T$ bins. The selection term, defined as gains minus losses, accounts for events whose acceptance changes: gains are assigned to the final bin of events that enter the selected sample, whereas losses are assigned to the initial bin of events that leave it. Their sum gives the total change in each bin. This decomposition distinguishes redistribution within the accepted sample from changes in its membership, allowing the suppression of the low-$\delta p_T$ peak and the enhancement at larger imbalance to be examined separately in terms of these two effects.

\subsection{T2K}

The T2K double-differential data on carbon and oxygen let us test the model in different angular regions. Both measurements considered here select charged-current $\nu_\mu$ interactions with an outgoing muon, no final-state pions, and at least one proton~\cite{T2K_old,t2k_newa}. Additional protons and neutrons are allowed. In events with more than one proton, the proton cuts apply to the highest momentum final-state proton, which is used with the muon to construct the imbalance observables. Table~\ref{tab:kinematic-cuts} gives the kinematic cuts for each measurement. For T2K, the NuWro calculation uses a spectral function for the QE initial state. We calculate the MEC contribution with the 2020 Valencia model~\cite{Sobczyk2020Valencia,Prasad2025}. This MEC model includes both two-particle--two-hole (2p2h) and three-particle--three-hole (3p3h) excitations, with outgoing-nucleon kinematics generated using the prescription developed for the NuWro implementation.

\begin{figure*}[!ht]
    \centering
    \includegraphics[width=\textwidth]{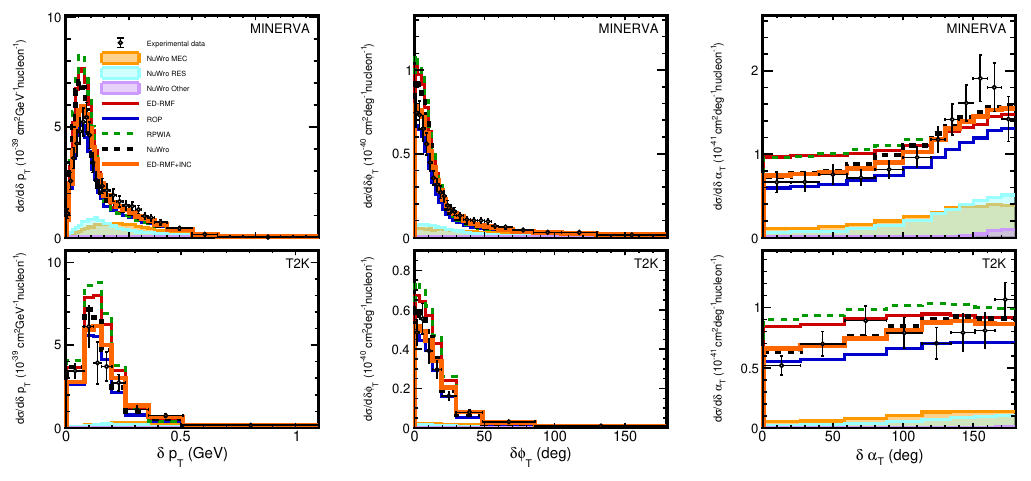}
\caption{Single-differential cross sections per target nucleon as functions of $\delta p_T$, $\delta\phi_T$, and $\delta\alpha_T$ (from left to right) for the low-energy MINER$\nu$A measurement (top) and the T2K measurement (bottom), both on hydrocarbon. Fig.~\ref{fig:fluxes} and Table~\ref{tab:kinematic-cuts} give the fluxes and kinematic cuts for the two samples. The curves give the total predictions, and the shaded histograms show the non-QE channels. The MEC contribution is calculated using the Valencia model as implemented in NuWro.}
    \label{fig:minerva-t2k}
\end{figure*}

Figure~\ref{fig:minerva-t2k} shows the $\delta p_T$, $\delta\phi_T$, and $\delta\alpha_T$ distributions for the earlier MINER$\nu$A and T2K measurements on hydrocarbon, comparing the data with theoretical predictions. For both experiments, propagating the ED-RMF events through the cascade lowers the predicted $\delta p_T$ peak. The most pronounced difference between the measured angular distributions is seen in $\delta\alpha_T$. The MINER$\nu$A cross section rises toward large angles, while the T2K data show a weaker angular dependence. The difference in angular dependence may reflect the different neutrino fluxes (Fig.~\ref{fig:fluxes}) and the different kinematic cuts on the muon and proton (Table~\ref{tab:kinematic-cuts}).

\begin{figure*}[!ht]
    \centering
    \includegraphics[width=\textwidth]{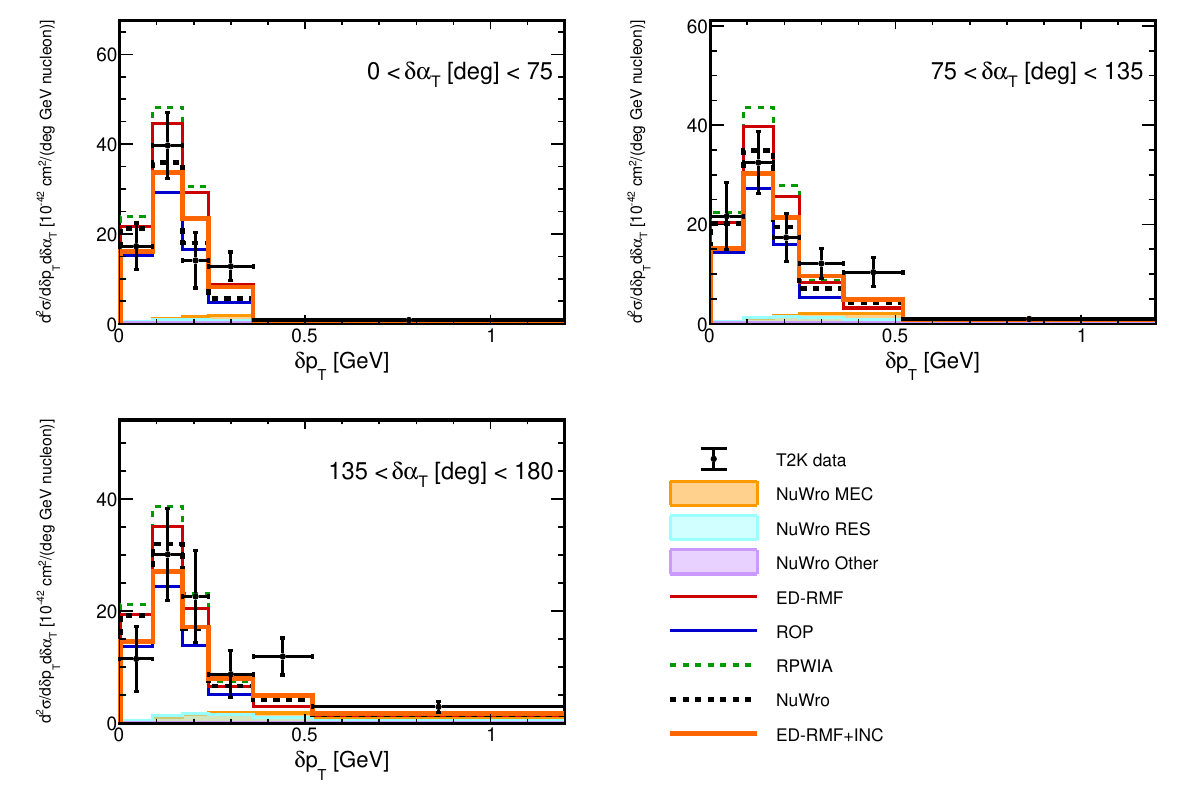}
    \caption{T2K $\nu_\mu$ CC$0\pi Np$ double-differential cross section per target nucleon on carbon~\cite{t2k_newa}, as a function of $\delta p_T$ in three $\delta\alpha_T$ intervals. Each panel gives the cross section per unit momentum and per degree in the indicated interval. The curves give the total predictions, and the shaded histograms show the non-QE channels.}
    \label{fig:t2k_dptc}
\end{figure*}

\begin{figure*}[!ht]
    \centering
    \includegraphics[width=\textwidth]{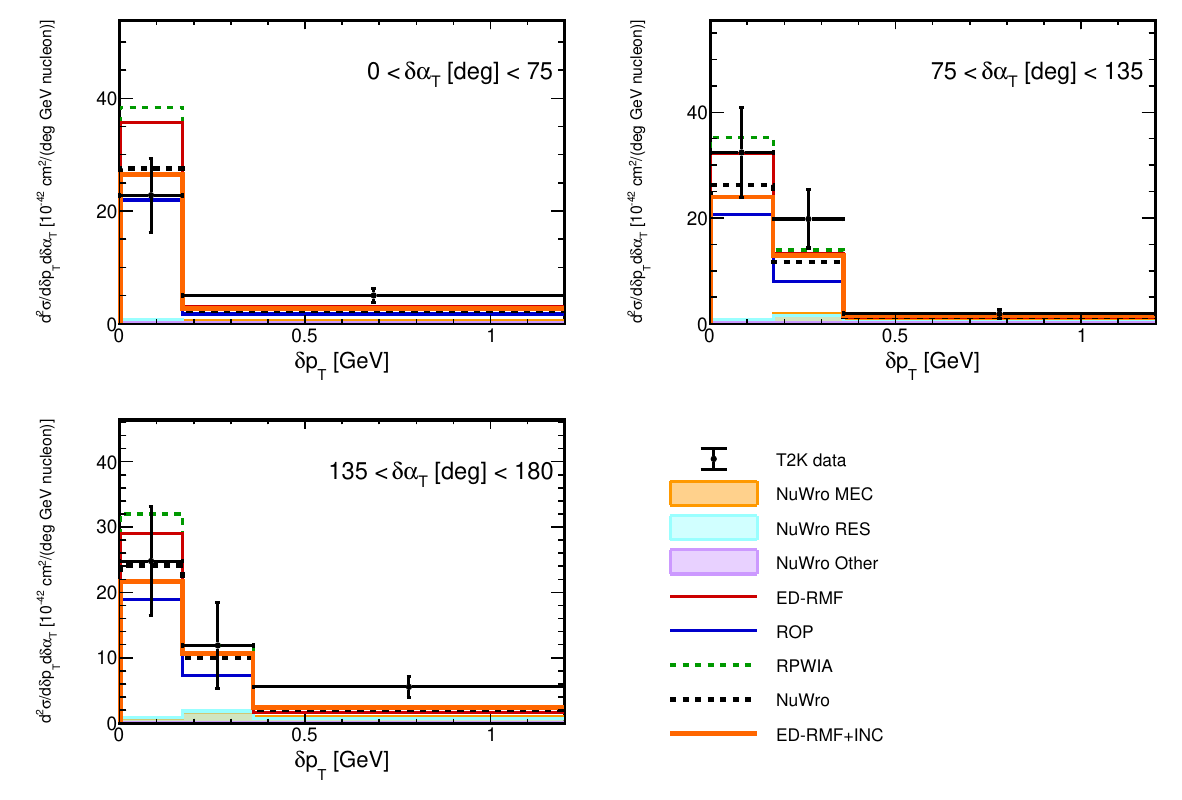}
    \caption{As in Fig.~\ref{fig:t2k_dptc} for oxygen~\cite{t2k_newa}, with the $\delta p_T$ binning of the oxygen measurement.}
    \label{fig:t2k_dpto}
\end{figure*}

The more recent T2K measurement on carbon and oxygen~\cite{t2k_newa} is double differential in $\delta p_T$ and $\delta\alpha_T$. Figures~\ref{fig:t2k_dptc} and~\ref{fig:t2k_dpto} show the $\delta p_T$ distributions in three angular intervals. On carbon, the cascade lowers the ED-RMF peak in all three intervals. At $135^\circ<\delta\alpha_T<180^\circ$, the ED-RMF+INC prediction remains below the measured central value in the $0.36$--$0.52$~GeV bin. In the lowest angular interval, a single oxygen bin covers \(0.17\)–\(1.20\) GeV in $\delta p_T$. The carbon measurement divides the same range into several bins, allowing the shape of the tail to be studied in more detail. 

\begin{figure*}[!ht]
    \centering
    \includegraphics[width=\textwidth]{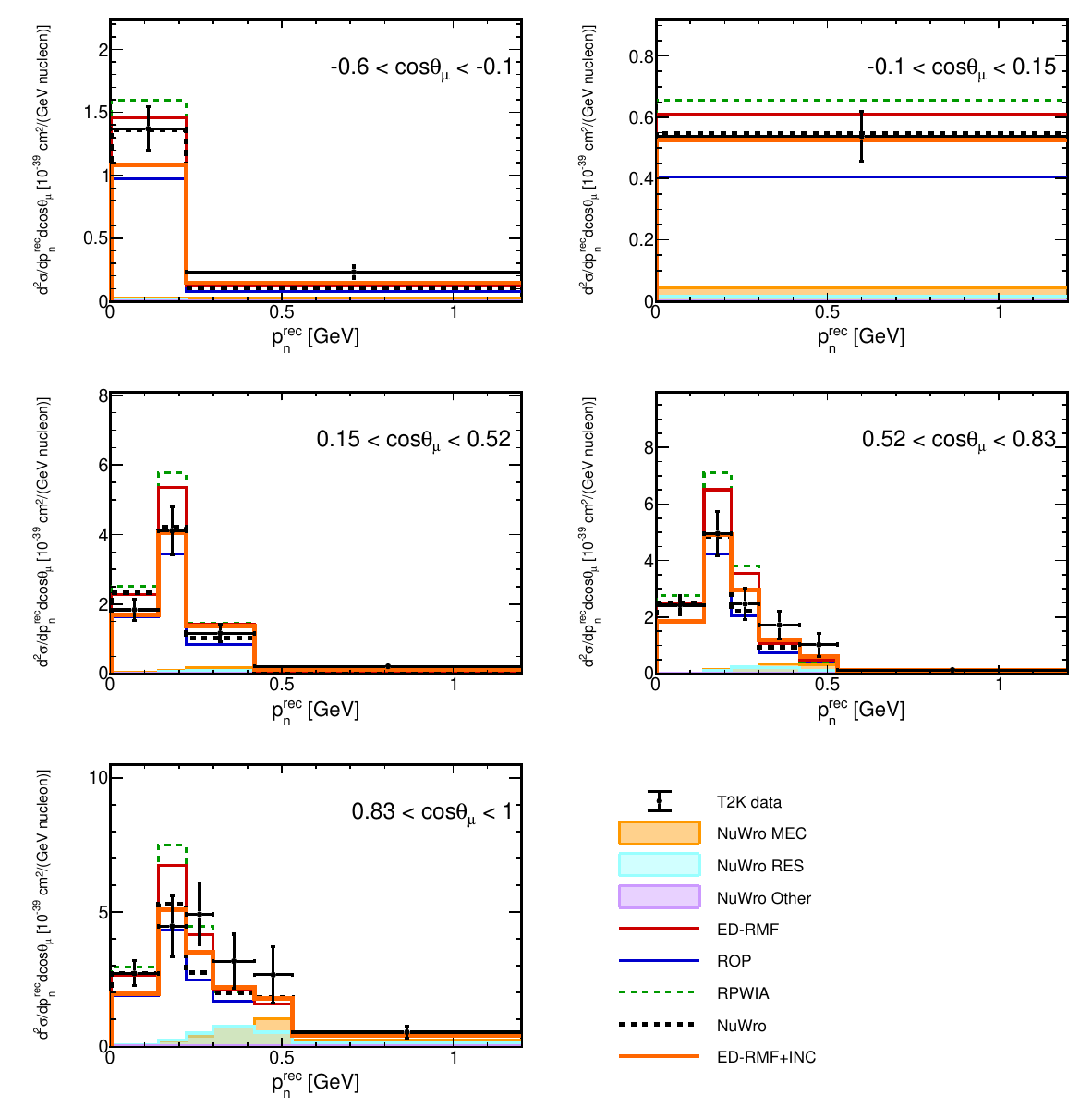}
    \caption{T2K $\nu_\mu$ CC$0\pi Np$ double-differential cross section per target nucleon on carbon~\cite{t2k_newa}, as a function of the inferred initial nucleon momentum $p_n^{\rm rec}$ in five intervals of $\cos\theta_\mu$. The reconstruction uses the outgoing muon and leading proton kinematics.}
    \label{fig:t2k_pnc}
\end{figure*}

\begin{figure*}[!ht]
    \centering
    \includegraphics[width=\textwidth]{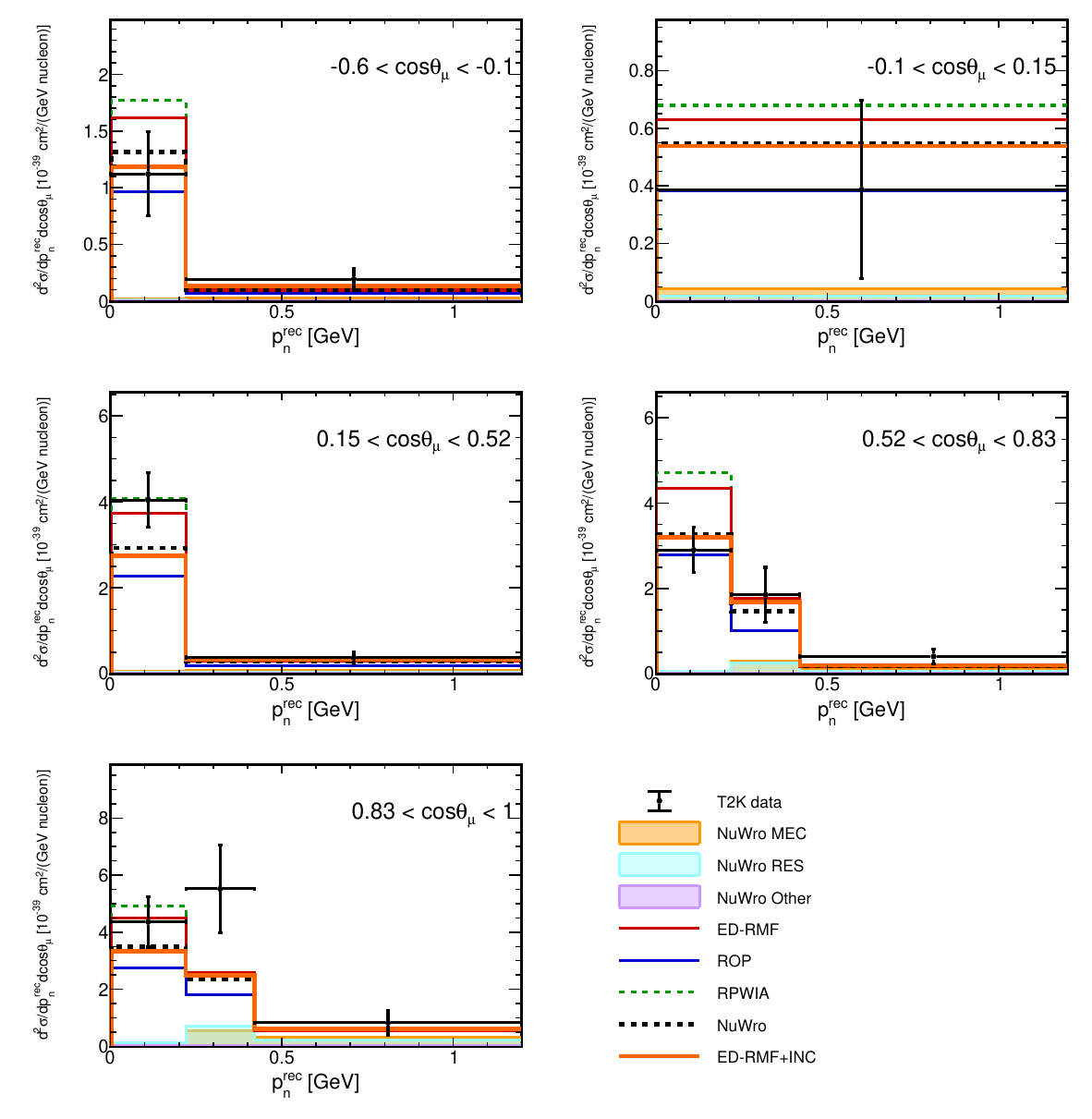}
\caption{As in Fig.~\ref{fig:t2k_pnc} for oxygen~\cite{t2k_newa}, with the momentum binning of the oxygen measurement.}
    \label{fig:t2k_pno}
\end{figure*}

Figures~\ref{fig:t2k_pnc} and~\ref{fig:t2k_pno} show the second double-differential measurement, in the inferred initial nucleon momentum and the muon scattering angle.
We denote the inferred momentum by $p_n^{\rm rec}$ ($p_N$ in Ref.~\cite{t2k_newa}). It is reconstructed under the quasielastic hypothesis, using
\begin{equation}
  p_n^{\rm rec}=\sqrt{\delta p_T^2+p_L^2}, \qquad
  p_L=\frac{1}{2}\left(R-\frac{M_{A'}^2+\delta p_T^2}{R}\right),
\end{equation} 
where $R=M_A+k_{\mu, L}+p_{p,L}-E_\mu-E_p$. Here $M_A$ is the target nucleus mass, $k_{\mu, L}$ and $p_{p,L}$ are the components of the muon and leading-proton momenta along the beam, and $E_\mu$ and $E_p$ are their total energies. For the residual nucleus, T2K uses $M_{A'}=M_A-m_p+\langle\epsilon\rangle_p$, with $m_p$ the proton mass and $\langle\epsilon\rangle_p=26.1$~MeV for carbon and $23.0$~MeV for oxygen~\cite{t2k_newa}. This parameter is fixed for each target and is independent of the neutron shell in the QE calculation.

On carbon, for $0.15<\cos\theta_\mu<0.52$, the cascade brings the ED-RMF prediction close to the measured central value in the peak bin. On oxygen, in the most forward angular interval ($0.83<\cos\theta_\mu<1$), all the predictions lie below the measured central value in the second momentum bin, $0.22$--$0.42$~GeV. For $-0.10<\cos\theta_\mu<0.15$, both measurements constrain only the integrated yield over \(0<p_n^{\rm rec}<1.20\) GeV, since this range is covered by a single bin. This slice therefore constrains the yield over that momentum range but gives no information on the shape within it. Including the correlations between the carbon and oxygen measurements, the cascade reduces the joint $\chi^2$ from 69.36 to 24.27 for the 25 bins in $(\delta p_T,\delta\alpha_T)$ and from 75.80 to 39.27 for the 30 bins in $(p_n^{\mathrm{rec}},\cos\theta_\mu)$ (Table~S3 of the Supplemental Material~\cite{SupMat}).

\subsection{MicroBooNE}

The MicroBooNE electron-neutrino sample on argon tests how proton rescattering affects events selected with exactly one proton above threshold. The measurement~\cite{microboone} selects charged-current electron-neutrino interactions on argon with kinetic energy $T_e>30$~MeV, exactly one proton with $T_p>50$~MeV, and $\cos\theta_{ep}>-0.9$, where $\theta_{ep}$ is the electron--proton opening angle. Additional protons below threshold and neutrons of any kinetic energy are allowed. The signal excludes charged pions with kinetic energy above 40~MeV, as well as neutral pions and heavier mesons at any kinetic energy. The requirement of exactly one visible proton makes the sample sensitive to secondary processes that produce additional protons above threshold.

In addition to $\delta p_T$ and $\delta\alpha_T$, MicroBooNE reports the reconstructed missing-momentum magnitude $p_n^{\rm rec}$ and its angle $\alpha_{3D}$ relative to the reconstructed momentum-transfer direction. The neutrino energy is estimated calorimetrically as
\begin{equation}
    E_{\rm cal}=E_e+T_p+30.9~\mathrm{MeV},
\end{equation}
where $E_e$ is the total electron energy. Defining~\cite{microboone}
\begin{equation}
    \mathbf q_{\rm rec}
    =E_{\rm cal}\hat{\mathbf z}-\mathbf k_e,
    \qquad
    \mathbf p_n^{\rm rec}
    =\mathbf p_p-\mathbf q_{\rm rec},
\end{equation}
with $\hat{\mathbf z}$ along the neutrino beam, the observables are
\begin{equation}
    p_n^{\rm rec}=|\mathbf p_n^{\rm rec}|,
    \qquad
    \alpha_{3D}
    =\arccos\!\left(
    \frac{\mathbf q_{\rm rec}\cdot\mathbf p_n^{\rm rec}}
    {|\mathbf q_{\rm rec}|\,|\mathbf p_n^{\rm rec}|}
    \right).
\end{equation}

\begin{figure*}[!ht]
    \centering
    \includegraphics[width=\textwidth]{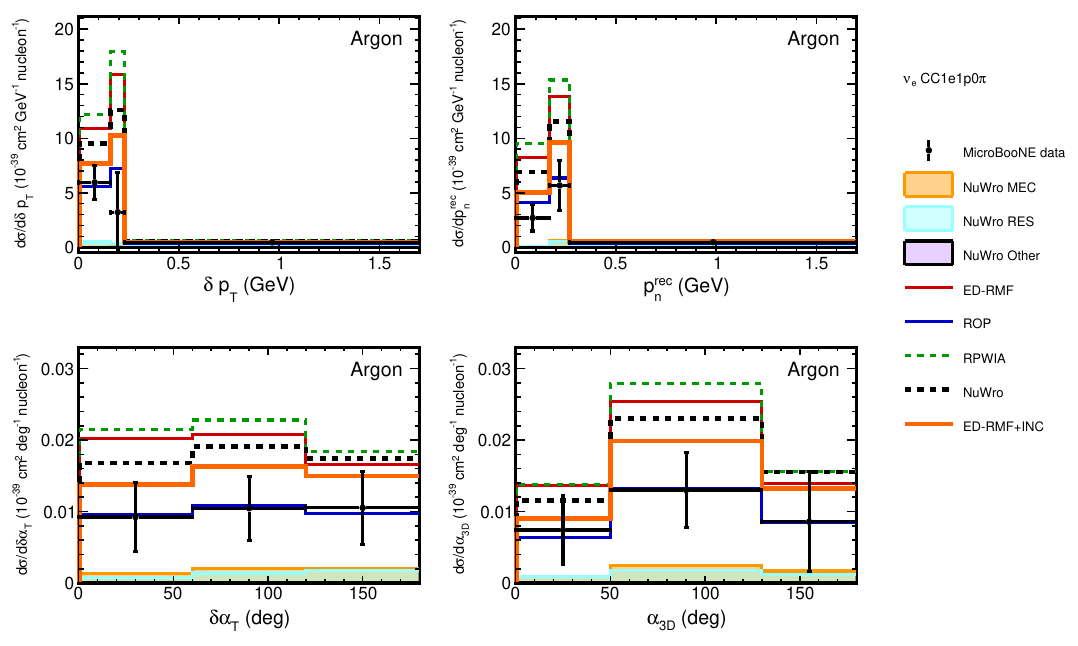}
    \caption{Flux-averaged differential cross sections per target nucleon for the MicroBooNE $\nu_e$ CC$1e1p0\pi$ selection on argon~\cite{microboone}. The upper panels give $\delta p_T$ and $p_n^{\rm rec}$ and the lower panels give $\delta\alpha_T$ and $\alpha_{3D}$. The sample requires exactly one proton with kinetic energy above 50~MeV. Each prediction includes the additional smearing matrix for the corresponding observable.}
    \label{fig:microboone}
\end{figure*}

For argon, the NuWro calculation uses a local Fermi gas for the QE initial state. We use the 2020 Valencia MEC model, as in the T2K comparison, and the EDAI-Ca parametrization~\cite{Cooper1993} for the ROP calculation. For each observable we apply the additional smearing matrix $A_C$ provided by MicroBooNE~\cite{microboone} to the model predictions in Fig.~\ref{fig:microboone}. The ROP result, including the common non-QE contribution, lies close to the experimental data in the three $\delta\alpha_T$ bins, although the prediction remains above the experimental measurement in the second $\delta p_T$ bin.

\begin{figure*}[!htbp]
    \centering
    \includegraphics[width=0.48\textwidth]{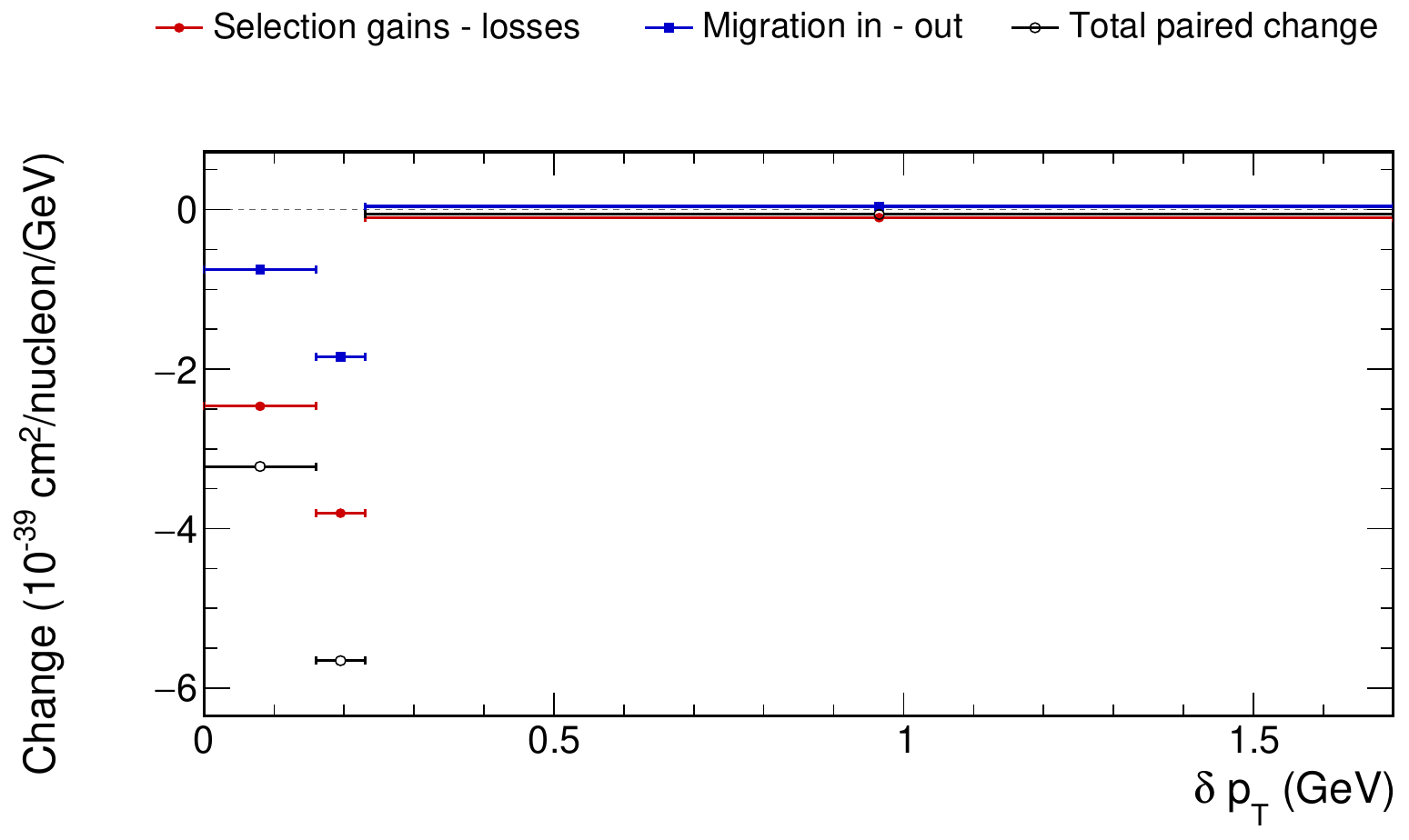}
    \hfill
    \includegraphics[width=0.48\textwidth]{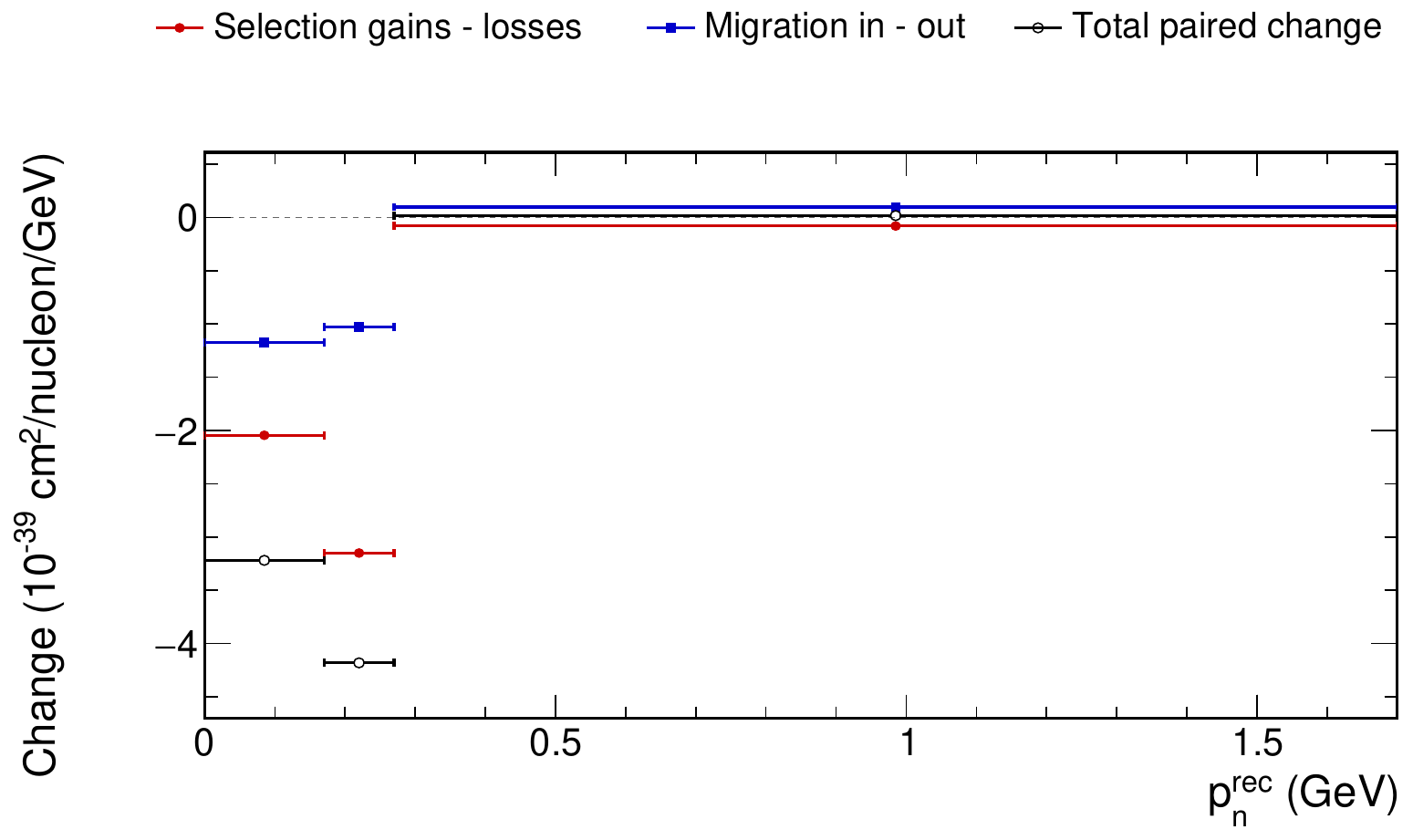}

    \par\medskip
    \includegraphics[width=0.48\textwidth]{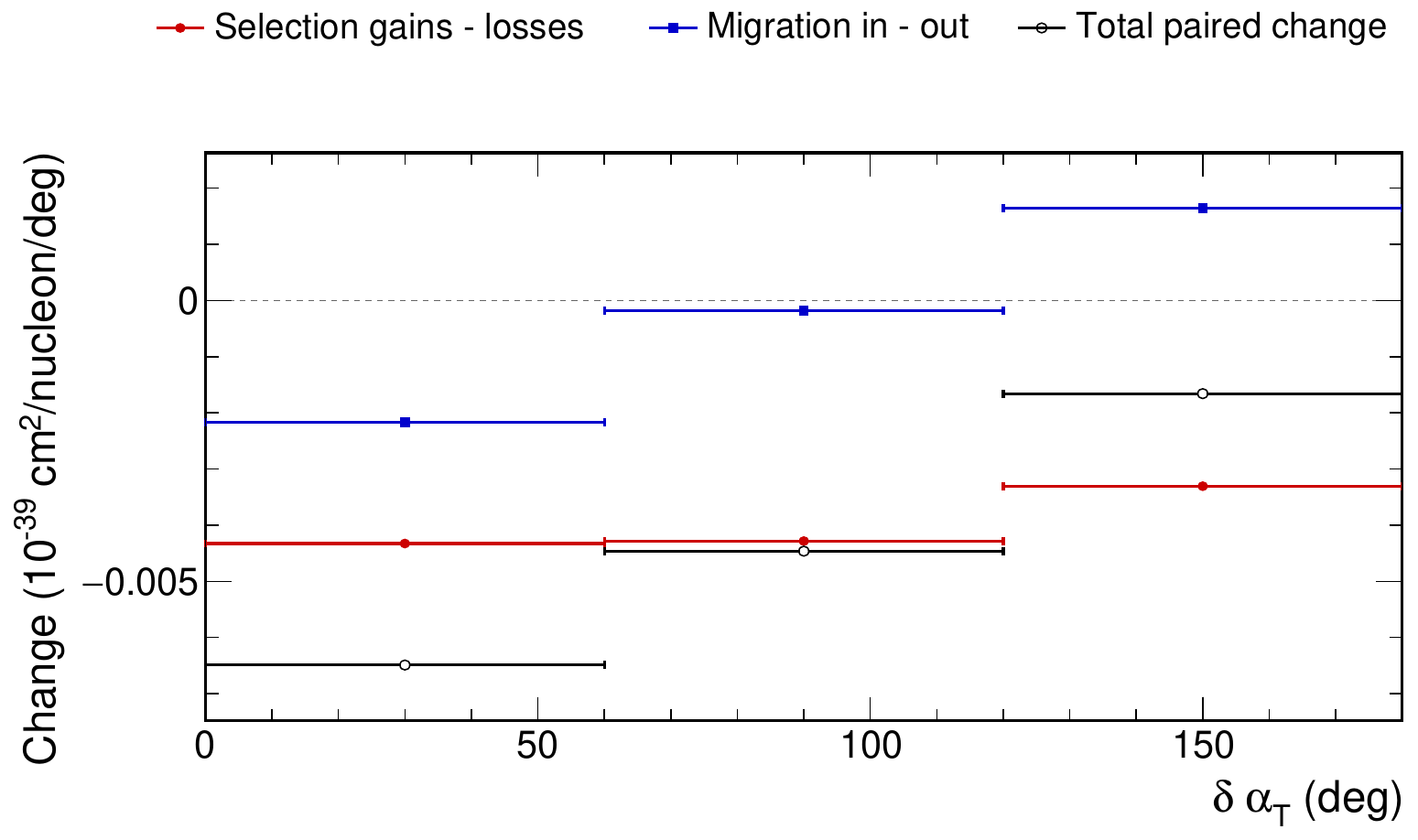}
    \hfill
    \includegraphics[width=0.48\textwidth]{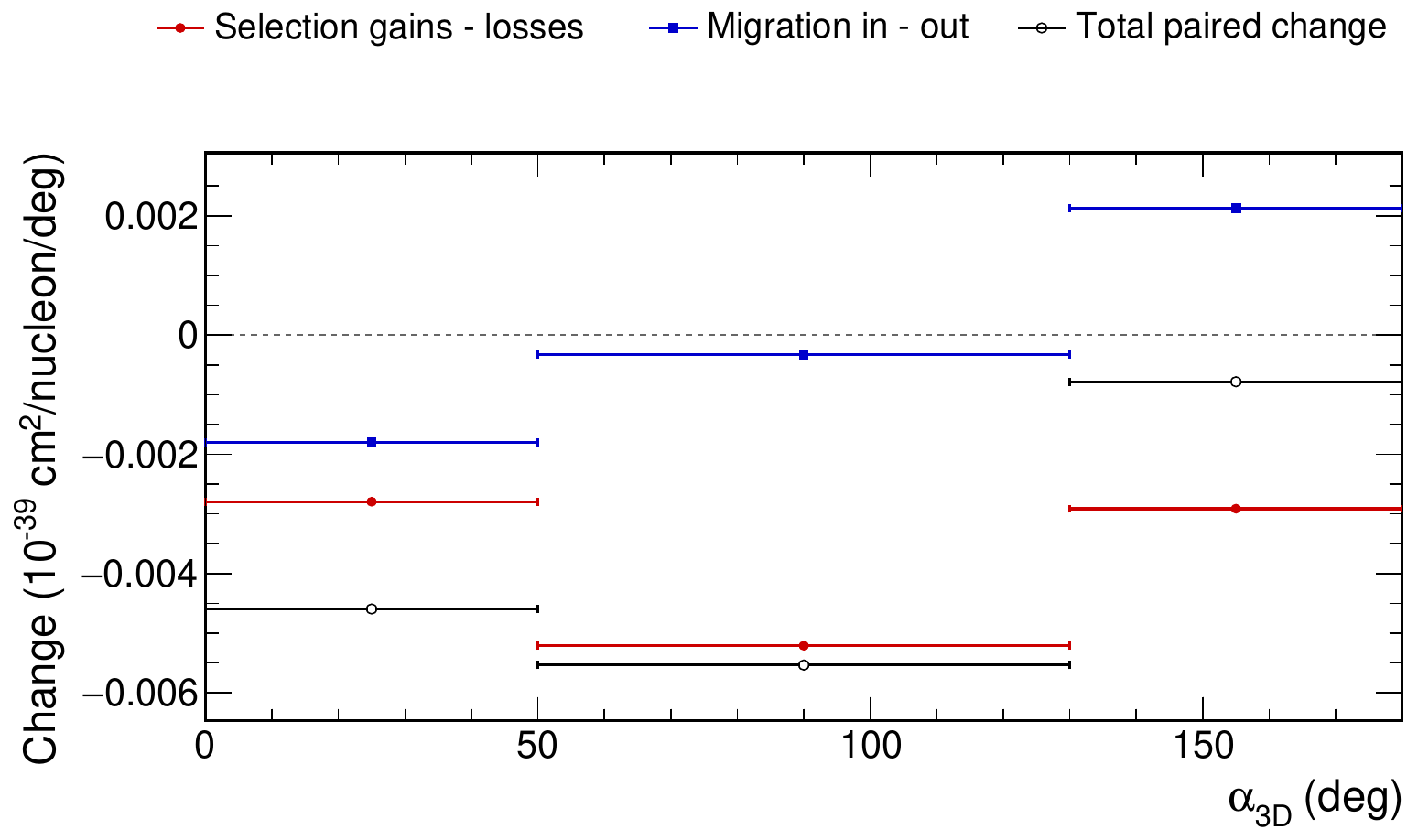}
    \caption{Cascade-induced change per target nucleon in the ED-RMF prediction for the MicroBooNE argon selection. Panel order and smearing matrices are those of Fig.~\ref{fig:microboone}. Red points give selection gains minus losses, blue points give net migration among events selected at both stages, and black points give their sum, corresponding to ED-RMF+INC minus ED-RMF in Fig.~\ref{fig:microboone}. Each term is shown after applying the corresponding $A_C$ matrix. Horizontal bars indicate experimental bin widths.}
    \label{fig:balance_argon}
\end{figure*}

For Fig.~\ref{fig:balance_argon} we first calculate the selection and migration contributions as integrated cross sections in the truth bins. Events outside the signal are counted separately from selected events with an undefined or out-of-range observable. For each contribution, we apply $A_C$ to the vector of integrated cross sections in the published bins and divide the result by the corresponding bin widths. Their sum gives the difference between the ED-RMF+INC and ED-RMF curves in Fig.~\ref{fig:microboone}. The non-QE contribution is common to both predictions and cancels in the difference. Both selection and migration reduce the strength in the first two bins of $\delta p_T$ and $p_n^{\rm rec}$. For the angular observables, there is a net loss of selected events in every bin. Migration removes strength at small angles and adds strength in the last bin of each angular distribution. In those last bins, the gain from migration partly offsets the net loss of selected events, so the cross section still decreases, but by a smaller amount.

\subsection{SBND}
SBND provides a second test on argon, using a muon-neutrino beam and different kinematic cuts. The measurement~\cite{SBND:2026TKI} selects CC $\nu_\mu$ interactions on argon with exactly one muon in the momentum range $0.22 \leq p_\mu < 1.0$~GeV and exactly one proton with $0.30 \leq p_p < 1.0$~GeV. The signal allows additional protons below $0.30$~GeV and neutrons of any momentum. Events containing a charged pion with momentum above $70$~MeV, a neutral pion, or a heavier meson are excluded. We use the same NuWro configuration as in the MicroBooNE comparison and apply the additional smearing matrix $A_C$ provided by SBND to each prediction before comparing it with the experimental data.

\begin{figure*}[!htbp]
      \centering
      \includegraphics[width=0.48\textwidth]{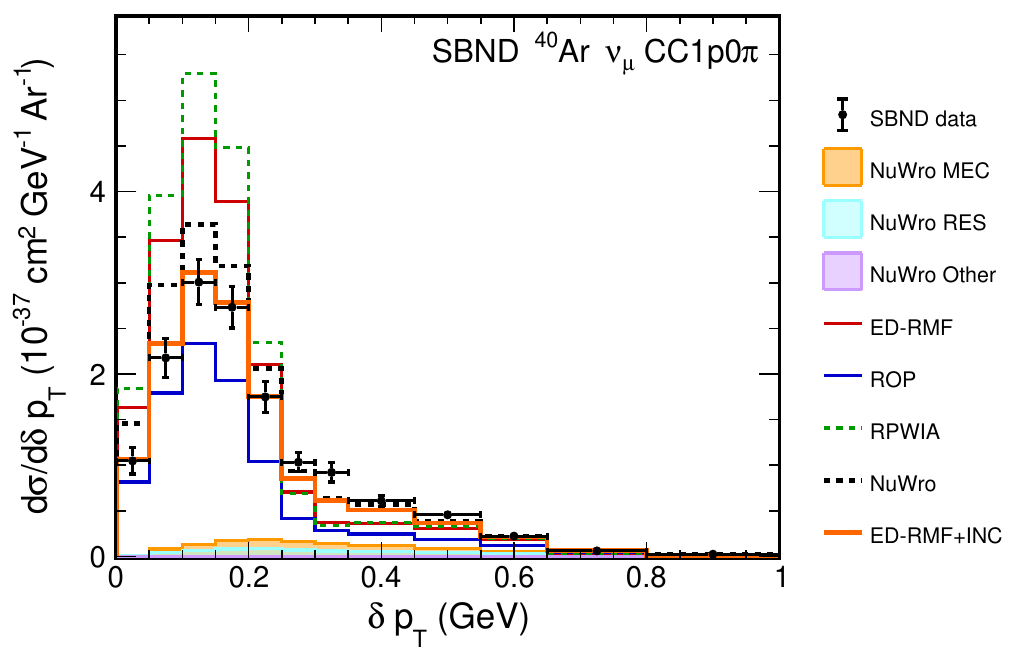}
      \hfill
      \includegraphics[width=0.48\textwidth]{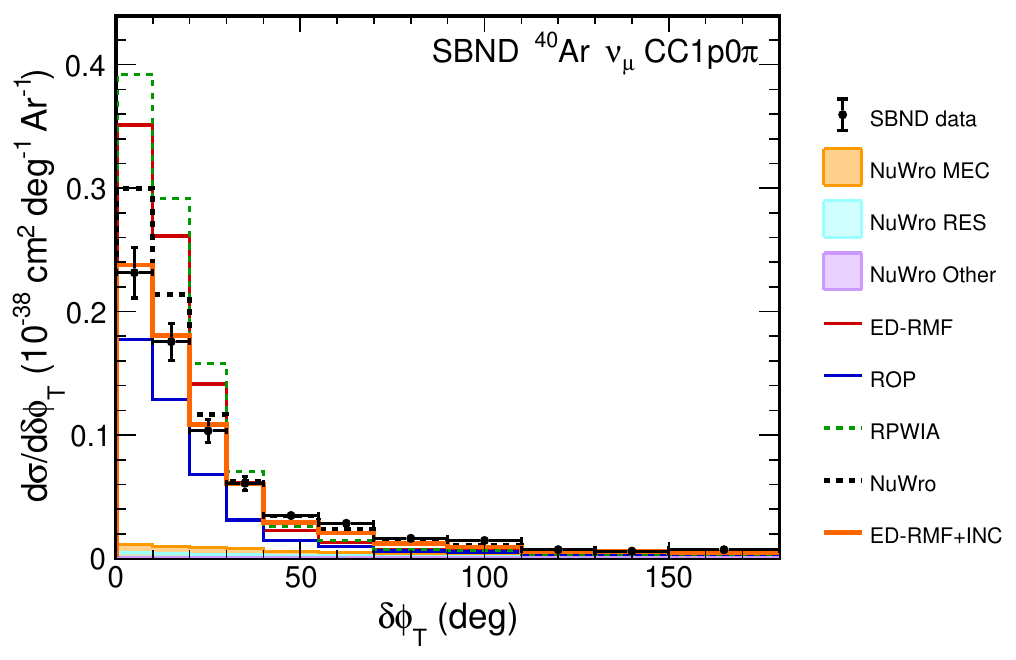}
      \par\medskip
      \includegraphics[width=0.48\textwidth]{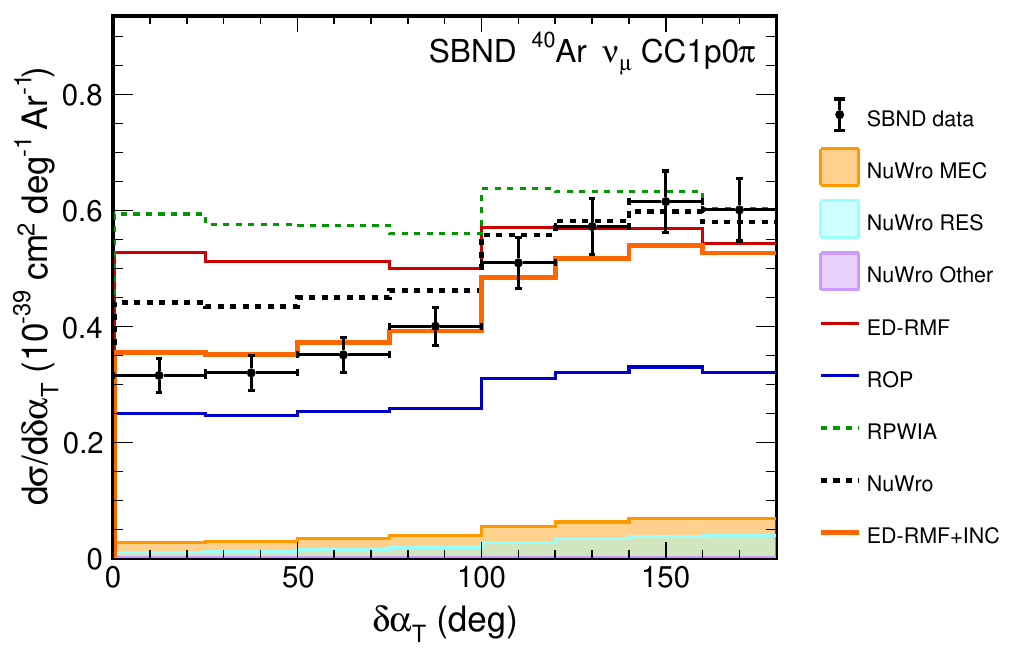}
        \caption{Flux-averaged differential cross sections per $^{40}$Ar nucleus for the SBND $\nu_\mu$ CC$1\mu1p0\pi$ selection on argon~\cite{SBND:2026TKI} as functions of the TKI variables. Each prediction includes the additional smearing matrix for the corresponding observable.}
      \label{fig:SBND_TKI}
\end{figure*}

The results for SBND as functions of the TKI are shown in Fig.~\ref{fig:SBND_TKI}. The models differ most clearly around the maximum of the $\delta p_T$ distribution, at $\delta p_T \simeq 0.12$~GeV. The RPWIA and ED-RMF models overestimate the peak, whereas ROP underestimates it. Including the intranuclear cascade in ED-RMF reduces the peak and brings the ED-RMF+INC prediction close to the data in the low-imbalance region. However, at intermediate imbalance, ED-RMF+INC falls below the measured values. The cascade also improves the agreement at small $\delta\phi_T$, where the muon and proton are nearly back-to-back in the transverse plane. The ED-RMF+INC model reproduces the magnitude and shape of the tail.

The $\delta\alpha_T$ distribution provides a complementary test of the angular dependence. The measured cross section nearly doubles from the lowest to the highest angular bin. ROP predicts a much weaker rise and lies below the data throughout, with the largest deficit at backward angles. RPWIA shows the opposite pattern: it substantially overestimates the forward bins but lies close to the data at backward angles. ED-RMF+INC follows the rise across the angular range, although it remains somewhat below the central values in the last bins. NuWro also approaches the data at backward angles but overestimates the cross section at small $\delta\alpha_T$.

The \(\delta\alpha_T\) comparison illustrates a broader pattern in the \(\chi^2\) results, with ROP giving the lowest values for all MicroBooNE observables and ED-RMF+INC for all SBND observables. 
For \(\delta\alpha_T\), ROP gives \(\chi^2=0.05\) for the three MicroBooNE bins. For the eight SBND bins, \(\chi^2=14.68\) for ED-RMF+INC and \(36.98\) for ROP (Tables~S4 and S5 of the Supplemental Material \cite{SupMat}). ROP lies close to the MicroBooNE central values but underestimates the rise toward large \(\delta\alpha_T\) seen by SBND.

The broader bins and larger uncertainties of the MicroBooNE measurement limit its sensitivity to this angular dependence. Although the nuclear target is common to both experiments, the $\nu_e$ and $\nu_\mu$ samples probe different flux-averaged kinematics.

\section{Conclusions}
In this work, we have used a common microscopic framework for quasielastic proton knockout to study semi-inclusive charged-current neutrino scattering. For the quasielastic channel, we have used relativistic mean-field shell-model wave functions for the bound neutron. We have described the outgoing proton with a relativistic plane wave (RPWIA) or with a distorted wave obtained from either a real, energy-dependent relativistic mean field (ED-RMF) or a complex relativistic optical potential (ROP). 
We have also propagated the ED-RMF events through the NuWro intranuclear cascade and used NuWro to calculate the non-quasielastic contributions.

We have compared our predictions with lepton–proton kinematic imbalance measurements from MINER$\nu$A, T2K, MicroBooNE, and SBND. The observables include the magnitude \(\delta p_T\) and components \(\delta p_{Tx}\) and \(\delta p_{Ty}\) of the transverse momentum imbalance, the angle \(\delta\alpha_T\) between the imbalance and the reversed transverse lepton momentum, and the departure \(\delta\phi_T\) from back-to-back emission in the transverse plane. The MINER$\nu$A measurements in a common beam show particularly clearly how the sensitivity to final-state interactions changes with the target.

We summarize the main findings of this study below.

\begin{itemize}
    \item The cascade suppression of the low-\(\delta p_T\) peak becomes more pronounced from carbon to lead. In the MINER\(\nu\)A medium-energy sample, ED-RMF and RPWIA overestimate the peak, with the largest excesses on iron and lead. The complex optical potential lowers the peak through absorption. Propagating the ED-RMF events through the NuWro cascade also lowers the peak and brings it closer to the data. By following the same events before and after the cascade, we have found that most of the reduction in the peak bin comes from a net loss of selected events. Migration within the selected sample also depletes the peak and adds strength at intermediate \(\delta p_T\). On carbon, the suppression persists when we use a spectral function for the initial state.

    \item The lead \(\delta\alpha_T\) distribution remains harder to reproduce. The calculations overestimate the cross section at small angles and underestimate it in the last bin. Replacing Valencia with rescaled SuSAv2 increases the predicted cross section at large angles and has little effect near the low-\(\delta p_T\) peak. The increase is too small to resolve the deficit in the last angular bin.

    \item The cascade improves the comparison with the T2K double-differential data. Including it improves the joint description of carbon and oxygen for both pairs of observables. On carbon, the cascade lowers the \(\delta p_T\) peak in all three \(\delta\alpha_T\) intervals. The prediction still falls below the data at intermediate \(\delta p_T\) in the largest-angle interval.

    \item The two argon samples favor different descriptions of proton propagation. ROP gives the lowest \(\chi^2\) for the MicroBooNE distributions, while ED-RMF+INC gives the lowest values for SBND. In the MicroBooNE one-proton sample, migration into the last angular bins partly offsets the net loss of selected events after experimental smearing. In SBND, the cascade brings the low-\(\delta p_T\) peak close to the data, although the prediction falls below the data at intermediate imbalance. With the non-QE contributions included, ROP gives an almost flat \(\delta\alpha_T\) distribution and underestimates the measured rise at large angles.
\end{itemize}

From this analysis, at least two questions remain. The first is what accounts for the shape of the lead \(\delta\alpha_T\) distribution. The second is how much of the difference between the two argon comparisons comes from the different fluxes, proton cuts, and binning. 
The event-by-event cascade analysis shows why the latter question matters. Rescattering can change both the kinematics of the accepted proton and whether the event is accepted at all.

Electron scattering offers a way to constrain the treatment of the outgoing proton at known energy and momentum transfer. Exclusive \((e,e'p)\) measurements that resolve states of the residual nucleus can test proton distortion and attenuation in the direct-knockout channel. Semi-inclusive electron measurements with proton cuts similar to those used here can test how much re-scattered strength remains in the selected sample. In neutrino scattering, varying the proton threshold or comparing samples with one and several observed protons on the same target and in the same beam would help quantify the effect of the event selection.

On the theory side, a further necessary step is to implement microscopic semi-inclusive predictions for the \(2p2h\) MEC contribution. This would allow us to test how the predicted proton kinematics affect the MEC contribution after the experimental cuts. Work in this direction, building on the calculation of Belocchi et al.~\cite{Belocchi:2025eix}, is in progress.

\acknowledgments  
  We would like to  thank R. González-Jiménez, G.D. Megias, J. González-Rosa, J.A. Caballero, A. De Pace, M. Martini and J. Nieves for their discussions regarding the results presented here.  This work has been partially supported by INFN under Project NUCSYS.
\bibliography{nuovo}
\end{document}